\documentclass[11pt,prd,onecolumn,amsmath,amssymb,aps,floats,floatfix,nofootinbib, superscriptaddress]{revtex4-2}

\usepackage[dvipsnames]{xcolor}
\usepackage[colorlinks=true,urlcolor=WildStrawberry,anchorcolor=blue,citecolor=RedViolet,filecolor=magenta,linkcolor=Blue,menucolor=blue,linktocpage=true]{hyperref}

\usepackage{orcidlink}
\usepackage[utf8]{inputenc} 
\usepackage{float} 
\usepackage[T1]{fontenc}
\usepackage{amsmath,amssymb}
\usepackage{graphicx}
\usepackage{booktabs}
\usepackage[scientific-notation=true]{siunitx} 
\usepackage{bm}
\usepackage{subfigure}

\graphicspath{{figures/}}

\definecolor{myred}{rgb}{.75,0,0}

\begin{document}

\title{Non-Gaussianity from an upward step in a single-field inflationary potential and its imprint on primordial black holes and scalar-induced gravitational waves}

\author{Xiang Zhang}
\affiliation{School of Physics, Sun Yat-Sen University, Guangzhou 510275, China}

\author{Zhao-Huan Yu}\email[Corresponding author. ]{yuzhaoh5@mail.sysu.edu.cn}
\affiliation{School of Physics, Sun Yat-Sen University, Guangzhou 510275, China}

\begin{abstract}

The non-Gaussianity of the curvature perturbation produced by a small upward step in a single-field inflationary potential is computed and propagated to generation of both primordial black holes and scalar-induced gravitational waves. Rather than truncating the perturbation at quadratic order, we use the full nonlinear relation between the curvature perturbation and its Gaussian part, which is reproduced almost exactly by a logarithmic map with a single parameter. This non-Gaussianity leaves the bulk of the distribution nearly Gaussian but makes its tail exponential, so that the abundance of primordial black holes grows by many orders of magnitude, whereas the induced gravitational-wave spectrum changes by only a few percent. Future experiments have the potential to probe the predicted signals.

\end{abstract}

\maketitle
\tableofcontents

\section{Introduction}\label{sec:intro}

Enhanced curvature perturbations on small scales can collapse into primordial black holes (PBHs)~\cite{Zeldovich:1967lct,Hawking:1971ei,Carr:1974nx,Carr:1975qj,Khlopov:2008qy} and source a stochastic background of scalar-induced gravitational waves (SIGWs)~\cite{Tomita:1967wkp,Matarrese:1997ay,Ananda:2006af,Baumann:2007zm,Saito:2008jc,Alabidi:2012ex,Cheng:2018yyr,Kohri:2018awv,Cai:2019bmk,Yuan:2019udt,Chen:2019xse,Pi:2020otn,Yuan:2019wwo,Yuan:2019fwv,Domenech:2020kqm,Liu:2021jnw,Domenech:2021ztg,Meng:2022low,You:2023rmn,Liu:2023pau,Liu:2023hpw,Terada:2025cto}.
In single-field inflation, such an enhancement typically requires a local feature in the potential, such as a near-inflection point, a saddle point, or an ultra-slow-roll (USR) stretch~\cite{Ivanov:1994pa,Ivanov:1997ia,Starobinsky:1992ts,Germani:2017bcs,Garcia-Bellido:2017mdw,Motohashi:2017kbs,Ballesteros:2017fsr,Bhaumik:2019tvl,Mishra:2019pzq,ZhengRuiFeng:2021zoz,Karam:2022nym,Karam:2023haj,Allegrini:2024ooy,Yogesh:2025hll,Briaud:2025hra,Allegrini:2025jha,Mohammadi:2025avz,Iovino:2025tcv,Zheng:2026guu}.
In particular, an inflaton traversing an upward step~\cite{Adams:2001vc,Inomata:2021tpx,Cai:2021zsp,Cai:2022erk,Kawaguchi:2023mgk,Thomas:2024ezg} provides a natural dynamical mechanism to amplify the primordial curvature power spectrum $\mathcal{P}_\zeta(k)$ by six to seven orders of magnitude relative to the value inferred from cosmic microwave background (CMB) observations.

Both the PBH abundance and the SIGW spectrum depend on the primordial non-Gaussianity of the curvature perturbation $\zeta$, with the former determined by the far tail of the probability distribution and the latter by the low-order correlation functions of $\zeta$.
In most studies of the PBH abundance~\cite{Byrnes:2012yx,Bugaev:2013vba,Young:2013oia,Atal:2018neu,Passaglia:2018ixg,Riccardi:2021rlf,Taoso:2021uvl,Meng:2022ixx,Escriva:2022pnz,Young:2022phe} and the SIGW spectrum~\cite{Nakama:2016gzw,Garcia-Bellido:2017aan,Cai:2018dig,Cai:2019elf,Unal:2018yaa,Yuan:2020iwf,Li:2023xtl,Atal:2021jyo,Adshead:2021hnm,Abe:2022xur,Yuan:2023ofl,Garcia-Saenz:2022tzu,Chen:2022dqr,Liu:2023ymk,Chang:2023aba,Perna:2024ehx,Zhou:2025djn,Caporali:2026qhc,Zhang:2026hqg,Li:2025met,Marriott-Best:2026ewq}, $\zeta$ has been expanded in powers of its Gaussian linear component $\zeta_\mathrm{G}$ up to fixed orders, with coefficients $f_{\rm NL}$, $g_{\rm NL}$, etc.
Nevertheless, truncations on this expansion are insufficient for computing the PBH abundance, which is highly sensitive to the tail of the probability distribution.

The $\delta N$ formalism~\cite{Starobinsky:1982ee,Starobinsky:1985ibc,Sasaki:1995aw,Wands:2000dp,Lyth:2004gb,Lyth:2005fi}, by contrast, gives $\zeta$ as a function of $\zeta_\mathrm{G}$, $\zeta=F(\zeta_\mathrm{G})$, to all orders~\cite{Cai:2018dkf,Atal:2019cdz,Hooshangi:2021ubn,Pi:2022ysn,Cai:2022erk,Kawaguchi:2023mgk,Caravano:2025diq}, and this full map can be used to compute the PBH abundance without truncation~\cite{Biagetti:2021eep,Kitajima:2021fpq,Ferrante:2022mui,Gow:2022jfb}.
A second source of nonlinearity arises at the collapse stage: whether a perturbation collapses is best assessed using the compaction function $\mathcal{C}$~\cite{Shibata:1999zs,Harada:2015yda,Musco:2018rwt,Yoo:2018kvb,Yoo:2020dkz,Harada:2023ffo,Young:2014ana,DeLuca:2022rfz,Raatikainen:2023bzk}, which is a nonlinear functional of the curvature profile.
Consequently, the density contrast inherits an unavoidable degree of non-Gaussianity even for an exactly Gaussian $\zeta$~\cite{DeLuca:2019qsy,Young:2019yug,Germani:2019zez,Kawasaki:2019mbl}.
For SIGWs, the full local map has been implemented numerically in lattice simulations~\cite{Zeng:2025cer,Caravano:2026hca} and estimated using the fully nonlinear superhorizon source~\cite{Iovino:2024sgs}, while analytic nonperturbative treatments have been applied to the curvature power spectrum~\cite{Veermae:2026yzz,Allegrini:2026jqt} and used to assess the validity of the perturbative expansion~\cite{Iovino:2025cdy}.

In this work, we compute the non-Gaussianity of an upward-step feature in the inflationary potential from first principles and propagate it consistently to both the PBH abundance and the SIGW spectrum.
We consider a Kachru-Kallosh-Linde-Trivedi (KKLT) potential plateau~\cite{Kachru:2003aw,Kachru:2003sx,Kallosh:2018zsi,Kallosh:2019jnl,Kallosh:2019hzo,Kallosh:2019eeu} modulated by a sigmoidal step, with three benchmarks whose SIGW signals target the PTA~\cite{NANOGrav:2023gor,NANOGrav:2023hvm,EPTA:2023xxk}, LISA~\cite{LISA:2017pwj}, and DECIGO/BBO~\cite{Kawamura:2011zz,Crowder:2005nr} frequency bands.
We first extract the full map $\zeta=F(\zeta_\mathrm{G})$ from the background dynamics with the $\delta N$ formalism and find that it is captured with remarkable accuracy by a one-parameter logarithmic profile~\cite{Atal:2019cdz}.
We then propagate this map into the compaction-function formalism~\cite{Ferrante:2022mui}, as previously done for a sharp upward step~\cite{Wang:2024nmd}, thereby combining the primordial nonlinearity with the nonlinear relation between $\zeta$ and $\mathcal{C}$ and evaluating the collapse threshold self-consistently on the non-Gaussian profile.
For the evaluation of SIGWs, we project the same map onto probabilists' Hermite polynomials~\cite{Veermae:2026yzz,Allegrini:2026jqt,Iovino:2025cdy}.
In this expansion, Mehler's formula resums the disconnected contributions of the tensor source to all orders in $\beta = 6 f_\mathrm{NL}/5$, with every self-contraction absorbed into the expansion coefficients, while the connected trispectrum is evaluated in closed form and its loop corrections are bounded exactly in real space.

The remainder of this paper is organized as follows.
In Sec.~\ref{sec:model}, we introduce the upward-step inflationary model.
In Sec.~\ref{sec:background}, we solve the background dynamics and compute the primordial power spectrum, while in Sec.~\ref{sec:ng} we extract the nonlinear map from the $\delta N$ formalism.
The resulting PBH abundance is computed in Sec.~\ref{sec:PBHs}, and the SIGW spectrum, together with its non-Gaussian corrections, is derived in Sec.~\ref{sec:SIGWs}.
Finally, we present our conclusions in Sec.~\ref{sec:conclusions}.

\section{The model}\label{sec:model}

The simplest models of inflation involve a single scalar field $\phi$, i.e., the inflaton field. The dynamics of $\phi$, minimally coupled to gravity, is governed by the action
\begin{equation}
	S = \int \mathrm{d}^4 x\, \sqrt{-g} \left[ \frac{1}{2} m_{\mathrm{Pl}}^{2} R + \frac{1}{2} g^{\mu\nu} \partial_\mu \phi \, \partial_\nu \phi - V(\phi) \right],
	\label{eq:action}
\end{equation}
where $m_\mathrm{Pl}$ is the reduced Planck mass, $R$ is the Ricci scalar, and $V (\phi)$ is the potential describing the self-interactions of the inflaton field.

Assuming that the potential has the form of a KKLT-type plateau \cite{Kachru:2003aw,Kachru:2003sx,Kallosh:2018zsi,Kallosh:2019jnl,Kallosh:2019hzo,Kallosh:2019eeu} modulated by a
sigmoidal upward step, we obtain
\begin{equation}
    V(\phi) = V_0\,\frac{\phi^n}{\phi^n+M^n}\left[1+\frac{A}{\mathrm{e}^{\mathcal{S}(\phi-\phi_\mathrm{d})}+1}\right].
\label{eq:V}
\end{equation}
The plateau $V_0\phi^n/(\phi^n+M^n)$ supports slow-roll inflation and provides the CMB normalization.
The sigmoid term $A/[\mathrm{e}^{\mathcal{S}(\phi-\phi_\mathrm{d})}+1]$ adds a step of relative height $A$ at field value $\phi_\mathrm{d}$, with steepness $\mathcal{S}$ and width $\Delta\phi\sim1/\mathcal{S}$.
As $\phi$ rolls through $\phi_\mathrm{d}$, it climbs the step, briefly decelerates, entering a transient USR phase, and then resumes slow roll.
During the step crossing, the second slow-roll parameter $\eta_H$ first becomes deeply negative and then jumps to positive values.
Such a structure is responsible for an enhanced peak in the primordial curvature power spectrum and for its associated non-Gaussianity.
Although the potential contains two shape parameters, $M$ and $n$, we shall set $M = m_\mathrm{Pl}/2$ and $n = 2$ for simplicity.

\begin{figure}[!t]
	\centering
    \includegraphics[width=.5\textwidth]{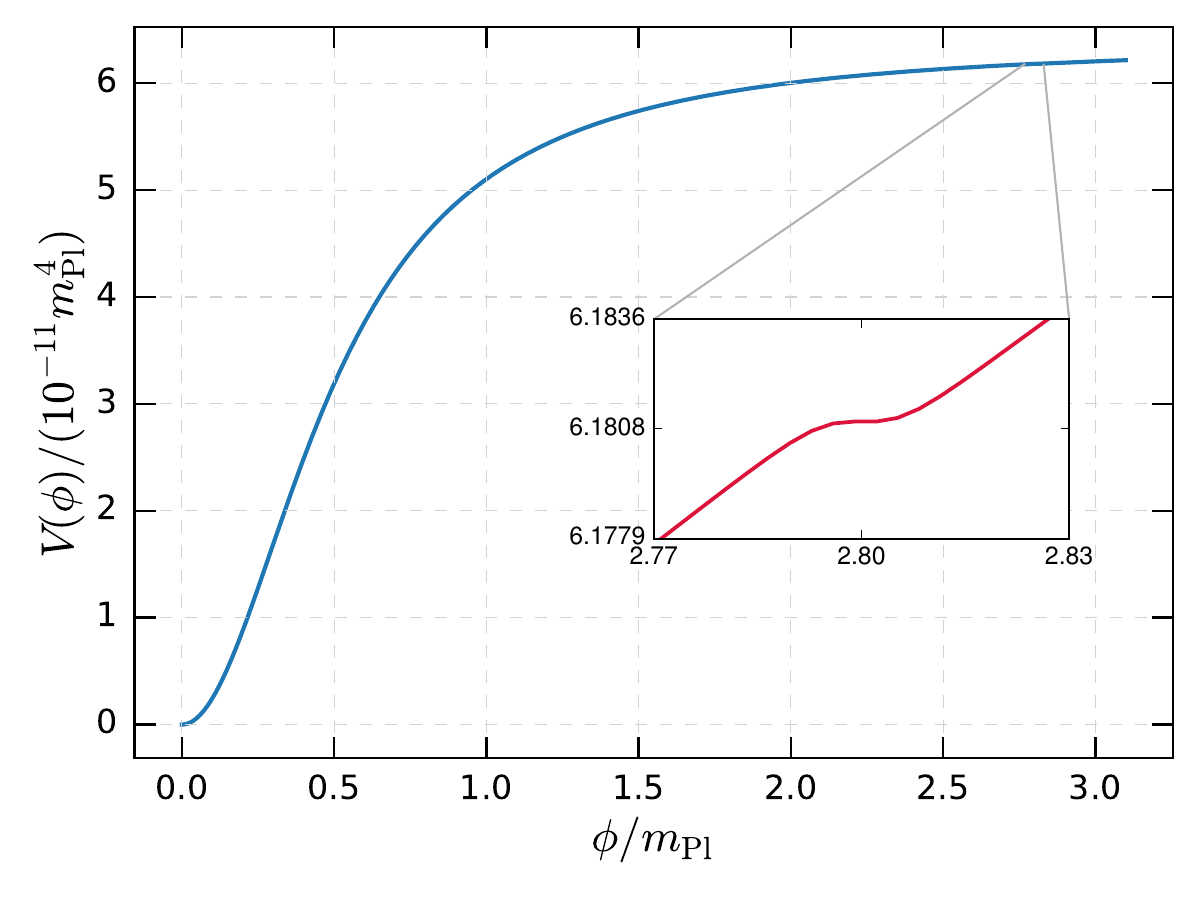}
	\caption{Inflationary potential for BP1, featuring a small localized upward step.}
	\label{fig:potential}
\end{figure}

To demonstrate the main features, we adopt three benchmark points (BPs), BP1, BP2 and BP3, in the parameter space, as listed in \autoref{tab:parameters}.
The BPs are chosen so that the resulting SIGW spectra fall within the sensitive frequency bands of current and future gravitational-wave (GW) experiments.
For each BP, $V_0$ is tuned to ensure that the primordial curvature power spectrum satisfies
$\mathcal{P}_\zeta(k_{\rm CMB})=2.1\times10^{-9}$~\cite{Planck:2018vyg}, where $k_{\rm CMB}=0.05~\rm {Mpc}^{-1}$ is the CMB pivot scale.
The step features in the potentials for these BPs are extremely small, since $A \ll 1$.
In \autoref{fig:potential}, we demonstrate the potential as a function of $\phi$ for BP1.
The step feature is highlighted in the inset, which provides a greatly magnified view.

\begin{table}[!t]
	\centering 
    \caption{Potential parameters of the three benchmark points.}
	\label{tab:parameters}
	\setlength{\tabcolsep}{10pt}
	\begin{tabular}{ccccc}
		\toprule
		 & $V_0/m_\mathrm{Pl}^4$ & $A$ & $\phi_\mathrm{d}/m_\mathrm{Pl}$ & $\mathcal{S}/m_\mathrm{Pl}^{-1}$ \\
		\midrule
		BP1 & $6.377082\times10^{-11}$ & $3.0273\times10^{-4}$ & $2.80$ & $300$ \\
		BP2 & $5.882373\times10^{-11}$ & $4.2164\times10^{-4}$ & $2.55$ & $300$ \\
		BP3 & $5.793977\times10^{-11}$ & $4.7495\times10^{-4}$ & $2.47$ & $300$ \\
		\bottomrule
	\end{tabular}
\end{table}

\section{Background dynamics and power spectrum}\label{sec:background}

For the spatially flat Friedmann-Lema\^\i tre-Robertson-Walker (FLRW) metric, the line element is given by $\mathrm{d}s^2=-\mathrm{d}t^2+a^2(t)\mathrm{d}\bm{x}^{2}$, where $a(t)$ is the scale factor. The background evolution of the inflaton field and the scale factor is governed by the following set of cosmological equations:
\begin{equation}
	\left\{\begin{aligned}
		& 3m_{\mathrm{Pl}}^{2}H^2=\rho_\phi=\frac{1}{2}\dot{\phi}^2+V(\phi),
		\\
		& \dot{H}=\frac{\ddot{a}}{a}-H^{2}=-\frac{1}{2m_{\mathrm{Pl}}^{2}}\dot{\phi}^{2},
		\\
		& \ddot{\phi}+3H\dot{\phi}+V^{\prime}(\phi)=0,
	\end{aligned}\right.
	\label{eq:cosmological equations}
\end{equation}
where an overdot denotes the derivative with respect to the cosmic time $t$, $H=\dot{a}/a$ is the Hubble parameter, and $V^{\prime}(\phi)=\mathrm{d}V/\mathrm{d}\phi$.

\begin{figure}[!t]
	\centering	\includegraphics[width=.5\textwidth]{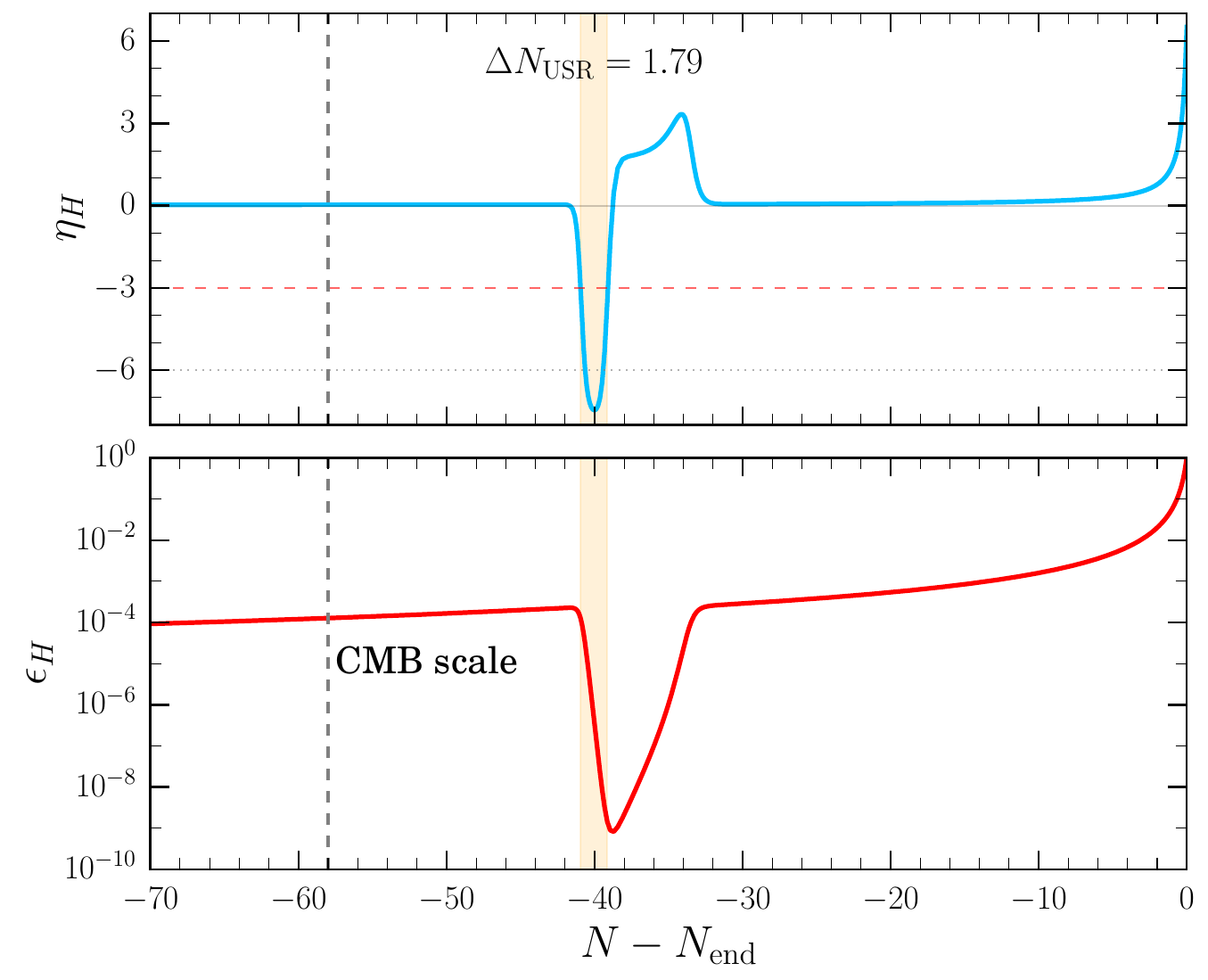}
	\caption{Evolution of the Hubble slow-roll parameters $\eta_H$ and $\epsilon_H$ as functions of $N-N_{\rm end}$ for BP1.}
	\label{fig:slowroll}
\end{figure}

The extent of inflation is indicated by the e-folding number $N$, defined as
\begin{equation}
	N(t) = \int_{t_{\mathrm{ini}}}^{t}H(\tilde{t})\,\mathrm{d}\tilde{t}=\int_{\phi(t_\mathrm{ini})}^{\phi(t)}\frac{H}{\mathrm{d}{\tilde{\phi}}/\mathrm{d}t}\,\mathrm{d}\tilde{\phi},
\end{equation}
where $t_\mathrm{ini}$ denotes the initial time of inflation. To address the main problems of the standard hot Big Bang model, a period of quasi-de-Sitter expansion lasting for $60$--$70$ e-folds is generally required. This can be achieved by a slowly rolling inflaton field. We adopt $N_*=58$ for the e-folding number between the horizon exit of the CMB pivot scale $k_*=0.05~\mathrm{Mpc}^{-1}$ and the end of inflation. The slow-roll phase of inflation is usually characterized by two Hubble slow-roll parameters \cite{Baumann:2009ds} 
\begin{align}
	\epsilon_{H} &\equiv -\frac{\dot{H}}{H^2}=\frac{1}{2m_\mathrm{Pl}^2}\left(\frac{\mathrm{d}\phi}{\mathrm{d}N}\right)^2,
	\\
	\eta_{H} &\equiv \frac{\mathrm{d}\ln\epsilon_{H}}{\mathrm{d}N}= 2\,\frac{\mathrm{d}^2\phi/\mathrm{d}N^2}{\mathrm{d}\phi/\mathrm{d}N}.
\end{align}
\autoref{fig:slowroll} shows $\epsilon_H$ and $\eta_H$ for BP1 as functions of $N - N_\mathrm{end}$, where $N_\mathrm{end}$ denotes the e-folding number at the end of inflation.
The upward step feature in the potential induces a brief USR phase, during which $\epsilon_H$ drops by several orders of magnitude before the field relaxes back onto the slow-roll attractor.

Using the horizon-crossing condition $k = aH$, we can establish the relation between the comoving wavenumber $k$ and the field value $\phi$ through
\begin{equation}
    k(\phi)= H(\phi)a(\phi)=H(\phi)a(t_{\mathrm{ini}})\exp\left(\int_{\phi(t_{\mathrm{ini}})}^{\phi}\frac{H}{\mathrm{d}{\tilde\phi}/\mathrm{d}t}\,\mathrm{d}\tilde{\phi}\right).
\end{equation}
For a homogeneous and isotropic Universe, the two-point correlation function of primordial curvature perturbations reads
\begin{equation}
	\langle \zeta(\bm{k}) \zeta(\tilde{\bm{k}}) \rangle \equiv (2\pi)^{3} \delta(\bm{k} + \tilde{\bm{k}}) \, {P}_\zeta(k)  	\equiv (2\pi)^{3} \delta(\bm{k} + \tilde{\bm{k}}) \, \frac{2\pi^2}{k^3} \, \mathcal{P}_\zeta(k),
	\label{eq:p_zeta}
\end{equation}
where $P_\zeta(k)$ is the power spectrum of curvature perturbations and $\mathcal{P}_\zeta(k)$ is its dimensionless version. Under the slow-roll approximation with $\epsilon_H \ll 1$ and $\eta_H \ll 1$, $\mathcal{P}_\zeta(k)$ is roughly given by \cite{Baumann:2009ds}
\begin{equation}
	\mathcal{P}_{\zeta}(k)=\frac{1}{8\pi^2}\left(\frac{H_k}{m_\mathrm{Pl}}\right)^2\frac{1}{\epsilon_{H,k}},
	\label{eq:Pzeta_sr}
\end{equation}
where the subscript $k$ indicates that $H$ and $\epsilon_H$ are evaluated at the Hubble crossing $k = aH$.

The dimensionless power spectrum $\mathcal{P}_{\zeta}(k)$ can be determined more accurately by making use of the Mukhanov-Sasaki equation \cite{Sasaki:1986hm,Mukhanov:1988jd}
\begin{equation}
	\frac{\mathrm{d}^2 v_k}{\mathrm{d}\eta^2}+\left(k^2-\frac{1}{z}\frac{\mathrm{d}^2 z}{\mathrm{d}\eta^2}\right)v_k=0,
	\label{eq:MS}
\end{equation}
where $v\equiv z\zeta$ is the Mukhanov-Sasaki variable with $z=a \dot{\phi}/H$ and $\eta$ is the conformal time defined by $\mathrm{d}\eta \equiv \mathrm{d}t/a$. At sufficiently early times, when a given mode $k$ is deep inside the Hubble horizon (i.e., $k \gg aH$), it is assumed to be in the Bunch-Davies vacuum state \cite{Bunch:1978yq}, which fixes the initial condition for the Mukhanov-Sasaki equation as
\begin{equation}
	v_k\to\frac{1}{\sqrt{2k}}\,\mathrm{e}^{-\mathrm{i}k\eta},\quad
	k \gg aH.
\end{equation}
As inflation proceeds, the mode becomes superhorizon ($k \ll aH$), and $|v_k|$ approaches a constant, whose value follows from solving the Mukhanov-Sasaki equation. The power spectrum is then given by
\begin{equation}
	\mathcal{P}_\zeta(k) = \frac{k^3}{2\pi^2} \left|\frac{v_k}{z}\right|^2.
	\label{eq:Pzeta}
\end{equation}

\begin{figure}[!t]
	\centering	\includegraphics[width=.5\textwidth]{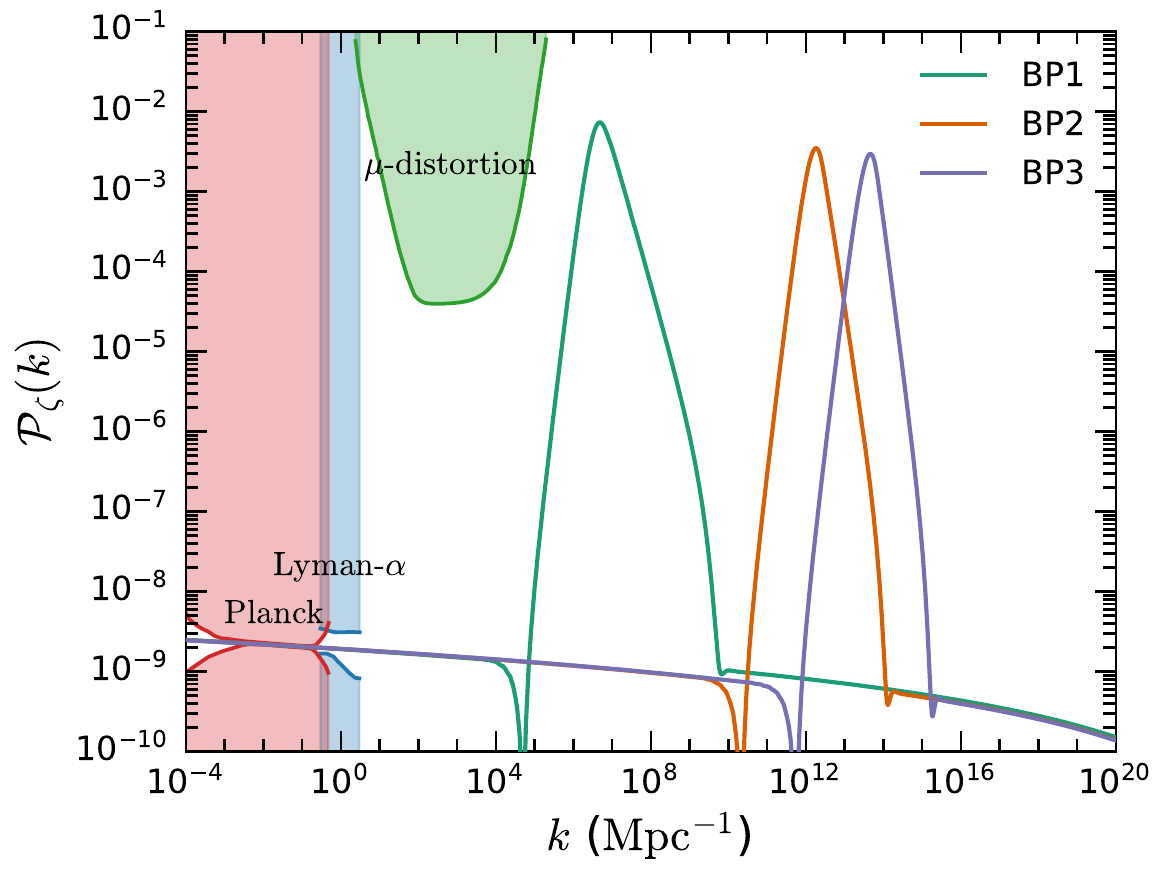}
	\caption{Primordial curvature power spectra as functions of the comoving wavenumber $k$ for the three BPs. The red-, blue-, and green-shaded regions are excluded by the Planck CMB observations \cite{Planck:2018jri}, the Lyman-$\alpha$ forest \cite{Bird:2010mp}, and the CMB $\mu\text{-distortion}$ \cite{Fixsen:1996nj}, respectively.}
	\label{fig:Pzeta}
\end{figure}

The resulting power spectra for the three BPs are shown in~\autoref{fig:Pzeta}, together with the constraints from the Planck CMB observations~\cite{Planck:2018jri}, the Lyman-$\alpha$ forest~\cite{Bird:2010mp} and the CMB $\mu$-distortion~\cite{Fixsen:1996nj}. The figure is generated with the \texttt{PBHbounds} code~\cite{kavanagh2019bradkav}.
We find that, in all three BPs, the upward step boosts the power spectra to $\mathcal{O}(10^{-3})$ at their peaks, enabling the production of PBHs and SIGWs.

\section{Non-Gaussianity}\label{sec:ng}

As the inflaton crosses the upward step, it decelerates sharply and, on the flat potential behind the step, enters a transient USR phase.
In this phase, the inflaton velocity decays, so a given superhorizon field perturbation $\delta\phi$ corresponds to an ever larger shift in the remaining e-folding number, and the curvature perturbation $\zeta$ keeps growing even though $\delta\phi$ is frozen~\cite{Kinney:2005vj}.
After the transition, the system relaxes to an attractor, and the dependence of the e-folding number on the initial field value becomes strongly nonlinear.
Single-field inflation therefore develops sizable local non-Gaussianity~\cite{Namjoo:2012aa,Martin:2012pe,Cai:2018dkf}.

We evaluate non-Gaussianity with the $\delta N$ formalism~\cite{Starobinsky:1982ee,Starobinsky:1985ibc,Sasaki:1995aw,Wands:2000dp,Lyth:2004gb,Lyth:2005fi}, in which each superhorizon patch evolves as an independent FLRW universe and $\zeta$ equals the perturbation of the e-folding number between an initial flat slice and a final uniform-density slice.
Expanding in the initial field perturbation, we have
\begin{equation}
	\zeta = N(\bar\phi+\delta\phi)-N(\bar\phi)= N'\,\delta\phi+\frac{1}{2} N''\,\delta\phi^2+\cdots,
	\label{eq:dN}
\end{equation}
where $\bar\phi$ is the background field value on the initial slice.
Denoting the Gaussian linear part as $\zeta_\mathrm{G}\equiv N'\,\delta\phi$, this takes the standard local form~\cite{Gangui:1993tt,Komatsu:2001rj,Lyth:2005fi}
\begin{equation}
	\zeta=\zeta_\mathrm{G}+\frac{3}{5}f_{\rm NL}\,\zeta_\mathrm{G}^2+\cdots,\qquad
	f_{\rm NL}=\frac{5N''}{6N'^{\,2}}.
	\label{eq:fnl}
\end{equation}
In slow roll, $N$ is nearly linear in $\delta\phi$ and $f_{\rm NL}$ is suppressed by the slow-roll parameters~\cite{Maldacena:2002vr}.
The upward step bends $N(\phi)$ and makes the map strongly nonlinear.
Since the produced PBH abundance is controlled by the large-$\zeta$ tail of the distribution, where the expansion in Eq.~\eqref{eq:fnl} is inadequate~\cite{Atal:2018neu,Atal:2019cdz,Hooshangi:2021ubn,Cai:2022erk}, we retain the full map $\zeta = F(\zeta_\mathrm{G})$.

We extract the map $F(\zeta_\mathrm{G})$ nonperturbatively from the homogeneous background equations.
On a slice $N = N_{\rm inj}$ inside the USR phase, after all modes of interest have left the Hubble radius, we shift the inflaton field, $\phi\to\bar\phi+\delta\phi$, while keeping the momentum $\pi\equiv{\rm d}\phi/{\rm d}N$ unperturbed, since the superhorizon $\delta\phi$ is frozen during the USR phase~\cite{Pi:2022ysn}.
Each patch then evolves through the rest of the USR phase, the USR-to-slow-roll transition, and up to the end of inflation.
The resulting map is insensitive to the choice of $N_{\rm inj}$ and applies to the entire peak structure of $\mathcal P_\zeta$.

After the USR phase, the system relaxes to an attractor phase in which $\zeta$ freezes. Following Ref.~\cite{Atal:2019cdz}, we describe the resulting map as\footnote{A more general logarithmic relation accounting for both field and momentum fluctuations in phase space was derived in Ref.~\cite{Pi:2022ysn}, of which the present form can be viewed as a specific limit.}
\begin{equation}
	\zeta = F(\zeta_\mathrm{G}) = -\frac{1}{\beta}\ln(1-\beta\zeta_\mathrm{G}).
	\label{eq:atal}
\end{equation}
where the parameter $\beta$ sets the strength of nonlinearity.
This logarithmic form arises when the nonattractor phase ends in a graceful exit~\cite{Atal:2019cdz}, i.e., a smooth transition to an attractor phase in which $\zeta$ freezes.

\begin{figure}[t]
	\centering
	\includegraphics[width=.5\textwidth]{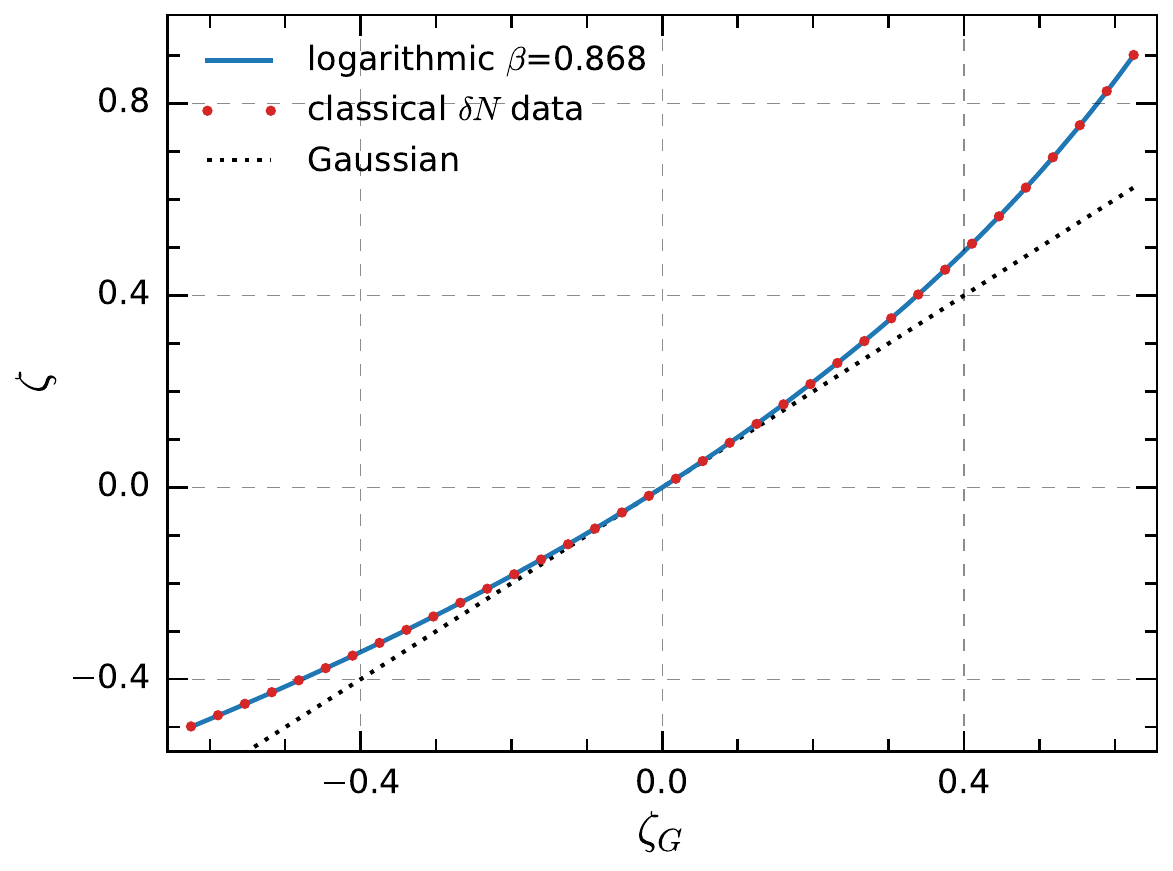}
	\caption{$\zeta = F(\zeta_\mathrm{G})$ for BP1 obtained from the $\delta N$ formalism (red dots), compared with the logarithmic fit to Eq.~\eqref{eq:atal} with $\beta=0.868$ (blue solid line) and the Gaussian case $\zeta=\zeta_\mathrm{G}$ (black dotted line).}
	\label{fig:deltaN_map}
\end{figure}

For exactly constant $\eta_H$ in this phase, one has $\beta=\eta_H/2$.
For a step of finite width, $\eta_H$ keeps evolving after the transition, so we determine $\beta$ by fitting the  one-parameter form \eqref{eq:atal} to the result of the $\delta N$ formalism~\eqref{eq:dN}.
For BP1, the fit gives $\beta=0.868$ and reproduces the map over the whole sampled range, as shown in~\autoref{fig:deltaN_map}.
The fit quality is excellent and clearly exhibits the deviation from the Gaussian limit.
The fit results for all the BPs are listed in~\autoref{tab:ng}.

\begin{table}[t]
	\centering
	\caption{Non-Gaussianity parameters of the BPs}
	\label{tab:ng}
	\setlength{\tabcolsep}{1em}
	\begin{tabular}{ccccc}
		\toprule
		    & $\sigma$ & $\beta$ & $f_{\rm NL}=5\beta/6$ & $\beta\sigma$ \\
		\midrule
		BP1 & $0.104$  & $0.868$ & $0.723$ & $0.090$ \\
		BP2 & $0.0627$ & $1.624$ & $1.354$ & $0.102$ \\
		BP3 & $0.0562$ & $1.905$ & $1.587$ & $0.107$ \\
		\bottomrule
	\end{tabular}
\end{table}

Expanding Eq.~\eqref{eq:atal} to second order gives $\zeta = \zeta_\mathrm{G} + \beta\zeta_\mathrm{G}^2/2 + \cdots$, which matches Eq.~\eqref{eq:fnl} with $f_{\rm NL}=5\beta/6$.
We find $\beta>0$ for all three BPs, implying that the positive, PBH-forming tail is enhanced.
The linear field $\zeta_\mathrm{G}$ is Gaussian, with variance $\sigma^2=\int\mathcal P_\zeta\,{\rm d}\ln k$ fixed by the linear spectrum.
The results for $\sigma$, $f_\mathrm{NL}$, and $\beta\sigma$ are also listed in~\autoref{tab:ng}.

\begin{figure}[t]
	\centering
	\includegraphics[width=.5\textwidth]{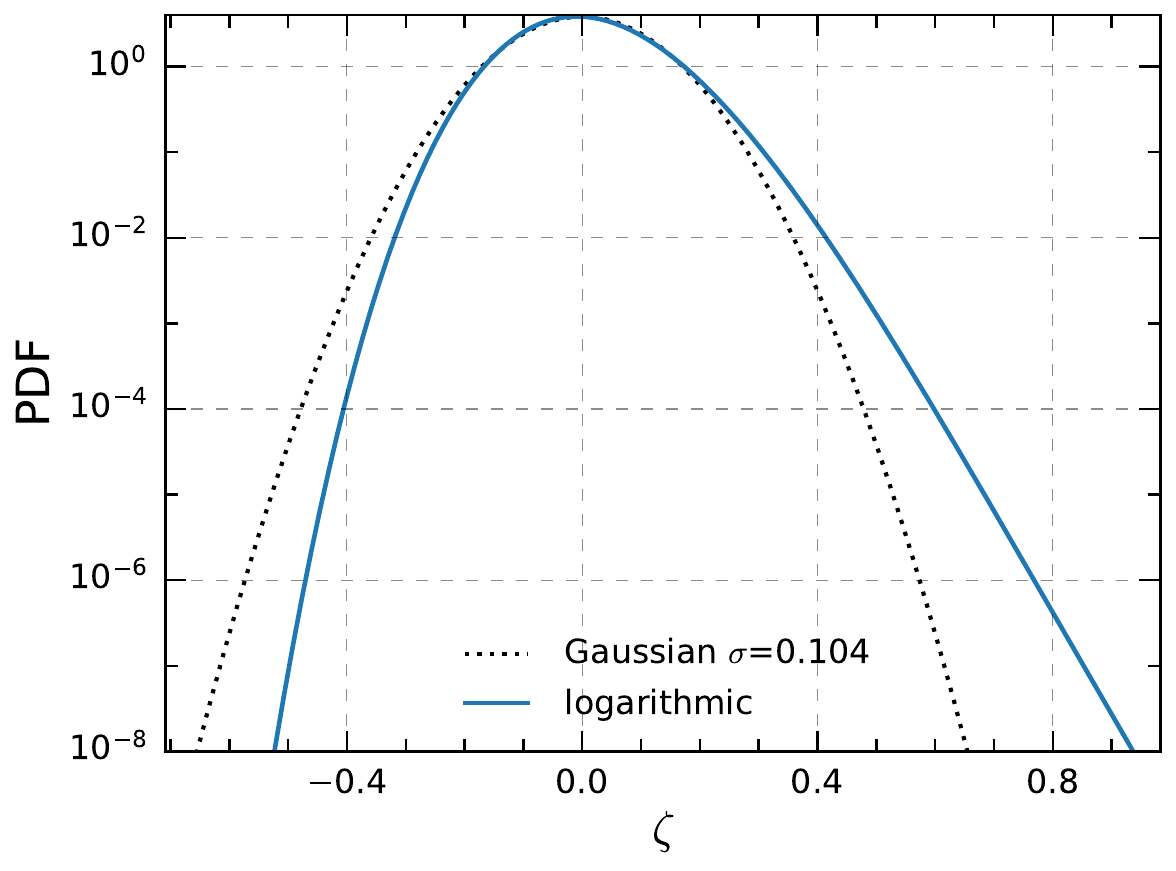}
	\caption{Non-Gaussian PDF of $\zeta$ for BP1, compared with the Gaussian distribution with standard deviation $\sigma = 0.104$.}
	\label{fig:zeta_pdf}
\end{figure}

Inverting Eq.~\eqref{eq:atal} leads to $\zeta_\mathrm{G}=(1 - \mathrm{e}^{-\beta\zeta})/\beta$, and the probability density function (PDF) of $\zeta$ follows from that of the Gaussian $\zeta_\mathrm{G}$:
\begin{equation}
	P(\zeta)=P_\mathrm{G}(\zeta_\mathrm{G})\,\frac{{\rm d}\zeta_\mathrm{G}}{{\rm d}\zeta}
	=\frac{1}{\sqrt{2\pi}\,\sigma}\exp\!\left[-\frac{(1-\mathrm{e}^{-\beta\zeta})^2}{2\beta^2\sigma^2}-\beta\zeta\right].
	\label{eq:pdf}
\end{equation}
For $\zeta\gg 1/\beta$, the Gaussian factor saturates at $\mathrm{e}^{-1/(2\beta^2\sigma^2)}$, and the PDF develops an exponential tail $P(\zeta)\propto \mathrm{e}^{-\beta\zeta}$~\cite{Pi:2022ysn}, as shown in~\autoref{fig:zeta_pdf} for the PDF for BP1.
This tail has the same exponential form as that of a finite-width upward step~\cite{Kawaguchi:2023mgk}.

Hubble patches with $\zeta_\mathrm{G}\geq 1/\beta$, for which the map \eqref{eq:atal} is undefined~\cite{Atal:2019cdz}, lie more than $1/(\beta\sigma)$ standard deviations from the mean.
Since \autoref{tab:ng} shows $\beta\sigma \simeq 0.1$ for all the BPs, they are negligible and can be discarded.
Because $\beta\sigma \simeq 0.1$, the bulk of the distribution remains near-Gaussian and the map only mildly reshapes the spectrum that sources the SIGWs. The non-Gaussian tail, however, strongly enhances the probability of the rare large-$\zeta$ fluctuations that form PBHs, and therefore has a large impact on the PBH abundance.

\section{Primordial black holes}\label{sec:PBHs}

When curvature perturbations of sufficiently large amplitudes reenter the Hubble horizon during the radiation-dominated era, the self-gravity of the resulting overdense regions overcomes the opposing radiation pressure, causing them to collapse promptly into PBHs.
The PBH mass is therefore linked to the horizon mass at the time of horizon reentry, $M_H \equiv 4\pi\rho_\mathrm{b}/(3H^3)$~\cite{Sasaki:2018dmp,Motohashi:2017kbs}, where $\rho_\mathrm{b}$ denotes the total background energy density of the Universe.
Using the Friedmann equation $\rho_\mathrm{b} = 3 m_\mathrm{Pl}^2 H^2$, this reduces to
\begin{equation}
	M_H = \frac{4\pi m_\mathrm{Pl}^2}{H}.
	\label{eq:MH}
\end{equation}
During the radiation-dominated era, $M_H$ is related to the comoving wavenumber $k$ of the perturbation by~\cite{Ferrante:2022mui}
\begin{equation}
	M_H \simeq 17\, M_\odot\, \left(\frac{g_*}{10.75}\right)^{-1/6}\!\left(\frac{k/\kappa}{10^6\,\mathrm{Mpc}^{-1}}\right)^{-2},
	\label{eq:MH_k}
\end{equation}
where
\begin{equation}
\kappa \equiv r_\mathrm{m} k_{\rm peak}
\end{equation}
connects the PBH-formation scale $r_\mathrm{m}$ (defined by Eq.~\eqref{eq:rm} below) to the spectral peak scale $k_{\rm peak}$, and $g_*$ denotes the effective number of relativistic degrees of freedom at horizon reentry.
Throughout this work, we adopt $g_* = 106.75$, corresponding to the full Standard Model content at high temperatures. The PBH mass $M_{\mathrm{PBH}}$ at formation is then given by a fraction of $M_H$, determined by critical-collapse scaling.

The present-day mass fraction of PBHs in total dark matter (DM) is defined as $f^\mathrm{tot}_{\mathrm{PBH}} \equiv \Omega_{\mathrm{PBH}}/\Omega_{\mathrm{DM}}$, where $\Omega_{\mathrm{PBH}}$ and $\Omega_{\mathrm{DM}}$ are the present-day PBH and DM energy densities in units of the critical density $\rho_\mathrm{c}$.
The Planck measurements of CMB give $\Omega_{\mathrm{DM}} h^2 \simeq 0.120$~\cite{Planck:2018vyg}, with $h$ denoting the Hubble constant in units of $100~\si{km~s^{-1}~Mpc^{-1}}$.
$f^\mathrm{tot}_{\mathrm{PBH}}$ can be written as
\begin{equation}
	f^\mathrm{tot}_{\mathrm{PBH}} = \int \mathrm{d}\ln M_{\mathrm{PBH}}\, f_{\mathrm{PBH}}(M_{\mathrm{PBH}}),
	\label{eq:fPBH_tot}
\end{equation}
where the differential PBH abundance is given by
\begin{equation}
	f_{\mathrm{PBH}}(M_{\mathrm{PBH}}) \equiv \frac{1}{\Omega_{\mathrm{DM}}}\frac{\mathrm{d}\Omega_{\mathrm{PBH}}}{\mathrm{d}\ln M_{\mathrm{PBH}}}.
	\label{eq:fPBH_def}
\end{equation}
Computing $f_{\mathrm{PBH}}(M_{\mathrm{PBH}})$ requires both a statistical criterion for deciding which curvature perturbations exceed the collapse threshold and a prescription for the resulting PBH mass spectrum.

\subsection{Compaction-function criterion}\label{sec:compaction}

Traditionally, the PBH abundance has been estimated using the Press-Schechter formalism~\cite{Press:1973iz,Carr:1975qj}, where the mass fraction at formation is determined by the probability that the smoothed density contrast $\delta$ exceeds a critical collapse threshold~\cite{Niemeyer:1997mt,Shibata:1999zs,Musco:2004ak,Polnarev:2006aa,Nakama:2013ica,Harada:2013epa,Young:2014ana} (see Ref.~\cite{Sasaki:2018dmp} for a review).
In this work, we adopt the same threshold-statistics framework but instead apply it to the compaction function, an approach now widely used for quantitative abundance computations~\cite{Germani:2018jgr,Musco:2020jjb,Ferrante:2022mui,Young:2022phe}. The compaction function naturally eliminates the arbitrary choice of a smoothing window, since a real-space top-hat form is built into its definition, and preserves the full nonlinear relation between the curvature perturbation $\zeta$ and the density contrast $\delta \equiv (\rho -\rho_\mathrm{b})/\rho_\mathrm{b}$~\cite{Young:2019yug,DeLuca:2019qsy,Germani:2019zez}.

Whether a cosmological perturbation collapses to form PBHs is governed by the compaction function~\cite{Shibata:1999zs,Harada:2015yda,Musco:2018rwt}, defined as
\begin{equation}
	\mathcal{C}(r, t) \equiv \frac{2[M(r,t) - M_\mathrm{b}(r,t)]}{R(r, t)}
	=\frac{2}{R(r, t)} \int_0^{R(r, t)} \mathrm{d}\tilde{R}\, 4\pi \tilde{R}^2 [\rho(r(\tilde{R}), t) - \rho_{\mathrm{b}}(t)],
	\label{eq:compaction}
\end{equation}
where the areal radius is $R(r, t) \equiv a(t) r \mathrm{e}^{\zeta(r)}$, and $r$ is the comoving radial coordinate appearing in the metric on superhorizon scales,
\begin{equation}
	\mathrm{d}s^2 = -\mathrm{d}t^2 + a(t)^2 \mathrm{e}^{2\zeta(r)} ( \mathrm{d}r^2 + r^2 \mathrm{d}\Omega^2 ).
	\label{eq:metric}
\end{equation}
Here, $M(r, t)$ is the Misner-Sharp mass within a sphere of areal radius $R(r, t)$, and $M_{\mathrm{b}}(r, t) \equiv 4\pi\rho_{\mathrm{b}}(t) R^3(r, t)/3$ is the background FLRW mass.
To evaluate $\rho(r(\tilde{R}), t)$ in Eq.~\eqref{eq:compaction}, $r$ must be expressed as a function of $\tilde{R}$ by inverting $\tilde{R} = a(t) r \mathrm{e}^{\zeta(r)}$.

At leading order in the gradient expansion~\cite{Tomita:1975kj,Salopek:1990jq,Shibata:1999zs,Polnarev:2006aa}, the density contrast is~\cite{Harada:2015yda,Musco:2018rwt,Yoo:2018kvb}
\begin{align}
	\delta &= \frac{\rho(r, t) - \rho_{\mathrm{b}}(t)}{\rho_{\mathrm{b}}(t)} = -\frac{4(1 + w)}{5 + 3w} \left( \frac{1}{aH} \right)^2 e^{-5\zeta(r)/2} \nabla^2 e^{\zeta(r)/2} \nonumber
	\\
	&= -\frac{2(1 + w)}{5 + 3w} \left( \frac{1}{aH} \right)^2 e^{-2\zeta(r)} \left[ \zeta''(r) + \zeta'(r) \left( \frac{2}{r} + \frac{1}{2}\zeta'(r) \right) \right],
    \label{eq:delta_zeta}
\end{align}
where $w$ is the equation-of-state parameter of the background fluid ($w=1/3$ in the radiation-dominated era). The time dependence of the density contrast is encoded in the comoving horizon scale $(aH)^{-1}$.
Substituting Eq.~\eqref{eq:delta_zeta} into Eq.~\eqref{eq:compaction}, the time dependence drops out, yielding a compaction function determined solely by the curvature profile $\zeta(r)$~\cite{Harada:2015yda,Yoo:2018kvb,Musco:2018rwt}:
\begin{equation}
	\mathcal{C}(r) = -2 f(w) r \zeta'(r) \left[ 1 + \frac{r}{2} \zeta'(r) \right], \qquad
	f(w) \equiv \frac{3(1 + w)}{5 + 3 w}.
	\label{eq:C_zeta}
\end{equation}
During the radiation-domination era, one has $f(w)=2/3$. Equation~\eqref{eq:C_zeta} is quadratic in $r\zeta'(r)$ and thus retains the full nonlinear relation between $\zeta$ and $\delta$, inducing an intrinsic non-Gaussianity in the compaction function even if $\zeta$ is purely Gaussian.

The characteristic scale $r_\mathrm{m}$ of the perturbation is defined by the maximum of the compaction function, corresponding to $\mathcal{C}'(r_\mathrm{m}) = 0$, which yields
\begin{equation}
	\zeta'(r_\mathrm{m}) + r_\mathrm{m} \zeta''(r_\mathrm{m}) = 0.
    \label{eq:rm}
\end{equation}
PBHs form when the peak value $\mathcal{C}(r_\mathrm{m})$ exceeds a threshold $\mathcal{C}_{\mathrm{th}}$~\cite{Harada:2013epa,Musco:2018rwt,Escriva:2019phb}. When the scale $r_\mathrm{m}$ crosses the horizon, $\mathcal{C}(r_\mathrm{m})$ coincides with the density contrast averaged over the sphere enclosed within $r_\mathrm{m}$~\cite{Musco:2018rwt,Musco:2020jjb}, so that $\mathcal{C}_{\mathrm{th}}$ directly matches the density contrast threshold calibrated in numerical relativity simulations.

\subsection{Shape-dependent threshold}\label{sec:threshold}

The threshold $\mathcal{C}_{\mathrm{th}}$ is not a universal constant. Numerical relativity simulations show that it depends on the spatial profile of the collapsing perturbation~\cite{Musco:2018rwt,Escriva:2019phb}, and hence on the shape of the curvature power spectrum~\cite{Germani:2018jgr,Musco:2020jjb}.
This shape dependence is encoded in a dimensionless profile parameter $\alpha$, which we compute for each BP directly from $\mathcal{P}_\zeta(k)$.

PBHs form from rare, high spatial peaks of $\zeta$. For $\beta>0$, the map $F(\zeta_\mathrm{G})$ in Eq.~\eqref{eq:atal} is strictly increasing on its domain $\zeta_\mathrm{G}<1/\beta$, so these peaks correspond one-to-one to high peaks of the Gaussian field $\zeta_\mathrm{G}$. For such peaks, the ensemble of profiles is sharply concentrated around the mean profile, which in the high-peak limit of peak theory~\cite{Bardeen:1985tr} takes the form
\begin{equation}
	\zeta_\mathrm{G}(r)=\mu \psi(r),
	\label{eq:mean_profile}
\end{equation}
where $\mu\equiv\zeta_\mathrm{G}(0)$ is the peak amplitude, and
\begin{equation}
	\psi(r) = \frac{1}{\sigma_0^2}\int\!\frac{\mathrm{d}k}{k}\,\frac{\sin(kr)}{kr}\,\mathcal{P}_\zeta(k)\,T^2(k,r_\mathrm{m}), \qquad
	\sigma_0^2 = \int\!\frac{\mathrm{d}k}{k}\,\mathcal{P}_\zeta(k)\,T^2(k,r_\mathrm{m}).
	\label{eq:psi}
\end{equation}
The linear transfer function $T(k,\eta)$ in the radiation-dominated era is defined as
\begin{equation}
	T(k,\eta) \equiv 3\left[\frac{\sin\left(k\eta/\sqrt{3}\right)-\left(k\eta/\sqrt{3}\right)\cos\left(k\eta/\sqrt{3}\right)}{\left(k\eta/\sqrt{3}\right)^3}\right].
	\label{eq:transfer}
\end{equation}
Evaluating $T(k, \eta)$ at horizon crossing $\eta = r_\mathrm{m}$ naturally suppresses subhorizon modes, so that $\zeta_\mathrm{G}(r)$ here is understood as the correspondingly filtered field~\cite{Musco:2020jjb}. The profile of $\zeta$ then follows from applying the nonlinear map to this mean profile, $\zeta(r)=F\big(\mu \psi(r)\big)$.

We evaluate the compaction function~\eqref{eq:C_zeta} on the mean profile $\zeta(r)=F\big(\mu\psi(r)\big)$, with $r_\mathrm{m}$ fixed by the maximum condition \eqref{eq:rm}. The profile parameter~\cite{Escriva:2019phb,Musco:2020jjb}
\begin{equation}
	\alpha \equiv -\frac{r_\mathrm{m}^2\,\mathcal{C}''(r_\mathrm{m})}
	{4\,\mathcal{C}(r_\mathrm{m})\left[1 - 3\,\mathcal{C}(r_\mathrm{m})/2\right]}
	\label{eq:alpha}
\end{equation}
measures the normalized curvature of the compaction function at its maximum and hence how sharply the perturbation is localized. The collapse threshold is then given by the analytic formula from Ref.~\cite{Escriva:2019phb} (see also Refs.~\cite{Musco:2020jjb,Inui:2024fgk,Shimada:2024eec}),
\begin{equation}
	\mathcal{C}_{\mathrm{th}}(\alpha)
	= \frac{4}{15}\,\mathrm{e}^{-1/\alpha}\,
	\alpha^{1-5/(2\alpha)}
	\left[\gamma\!\left(\frac{5}{2\alpha},\frac{1}{\alpha}\right)\right]^{-1},
	\label{eq:Cth}
\end{equation}
where $\gamma(z,x)$ is the lower incomplete gamma function. This result interpolates between $\mathcal{C}_\mathrm{th}\to2/5$ for $\alpha\to0$ and $\mathcal{C}_\mathrm{th}\to2/3$ for $\alpha\to\infty$.

Because $\mu$ enters $\mathcal{C}(r)$ nonlinearly through $\zeta(r) = F\big(\mu\psi(r)\big)$, the quantities $\alpha$ and $\mathcal{C}_\mathrm{th}$ depend on both $r_\mathrm{m}$ and $\mu$. The characteristic scale $r_\mathrm{m}$ and the threshold amplitude $\mu_\mathrm{th}$ are therefore determined simultaneously from
\begin{equation}
	\mathcal{C}'(r_\mathrm{m})\big|_{\mu = \mu_\mathrm{th}}=0,\qquad
	\mathcal{C}(r_\mathrm{m})\big|_{\mu = \mu_\mathrm{th}}=\mathcal{C}_\mathrm{th}\big(\alpha(r_\mathrm{m},\mu_\mathrm{th})\big),
	\label{eq:selfcons}
\end{equation}
with $\alpha$ given by Eq.~\eqref{eq:alpha}. We solve this system numerically by iterating on the value of $r_\mathrm{m}$ entering $T(k,r_\mathrm{m})$ until convergence. For a Gaussian $\zeta_\mathrm{G}$, $\mu$ merely rescales the profile, so $r_\mathrm{m}$, $\alpha$, and $\mathcal{C}_\mathrm{th}$ can be directly determined without solving for $\mu_\mathrm{th}$~\cite{Musco:2020jjb}, leaving only the self-consistency between $r_\mathrm{m}$ and $T(k,r_\mathrm{m})$. The resulting $\alpha_\mathrm{G}$, $\mathcal{C}_\mathrm{th}^\mathrm{G}$, and $\kappa_\mathrm{G} = r_\mathrm{m} k_{\rm peak}$ for the Gaussian profiles of the BPs, together with $\alpha_\mathrm{NG}$, $\mathcal{C}_\mathrm{th}^\mathrm{NG}$, $\mu_\mathrm{th}$, and $\kappa_\mathrm{NG} = r_\mathrm{m} k_{\rm peak}$ for the non-Gaussian ones, are listed in~\autoref{tab:derived}.

\begin{table*}[t]
    \centering
    \caption{Results for the Gaussian and non-Gaussian profiles of the BPs.}
    \label{tab:derived}
    \setlength{\tabcolsep}{.8em}
    \begin{tabular}{l cccc | ccccc}
        \toprule
         & \multicolumn{4}{c|}{Gaussian profile}
         & \multicolumn{5}{c}{Non-Gaussian profile} \\
         & $\alpha_\mathrm{G}$ & $\mathcal{C}_{\rm th}^\mathrm{G}$ & $\kappa_\mathrm{G}$ & $f_{\rm PBH}^\mathrm{tot,G}$
         & $\alpha_{\rm NG}$ & $\mathcal{C}_{\rm th}^{\rm NG}$ & $\mu_{\rm th}$ & $\kappa_{\rm NG}$ & $f_{\rm PBH}^{\rm tot,NG}$\\
        \midrule
        BP1
         & $3.15$ & $0.556$ & $2.73$ & $2.5\times10^{-15}$
         & $1.87$ & $0.525$ & $0.607$ & $2.08$ & $9.3\times10^{-4}$ \\
        BP2
         & $3.65$ & $0.565$ & $2.79$ & $5.5\times10^{-40}$
         & $1.45$ & $0.510$ & $0.465$ & $1.85$ & $2.0\times10^{-2}$ \\
        BP3
         & $3.79$ & $0.567$ & $2.80$ & $1.4\times10^{-49}$
         & $1.29$ & $0.503$ & $0.426$ & $1.78$ & $5.5\times10^{-1}$ \\
        \bottomrule
    \end{tabular}
\end{table*}

\subsection{Non-Gaussian statistics and the PBH abundance}\label{sec:critical}

By defining the Gaussian auxiliary compaction profile
\begin{equation}
	\mathcal{C}_\mathrm{G}(r) = -2f(w)\, r\, \zeta_\mathrm{G}'(r),
	\label{eq:CG}
\end{equation}
the compaction function of Eq.~\eqref{eq:C_zeta} decomposes into 
\begin{equation}
	\mathcal{C}(r) = \mathcal{C}_\mathrm{l}(r) - \frac{\mathcal{C}_\mathrm{l}^2(r)}{4f(w)},
	\label{eq:Cl}
\end{equation}
where $\mathcal{C}_\mathrm{l}(r) = F'\big(\zeta_\mathrm{G}(r)\big)\,\mathcal{C}_\mathrm{G}(r)$ is the linear component and the second term is a quadratic correction.
In the Gaussian limit, we have $F'\big(\zeta_\mathrm{G}(r)\big)=1$ and $\mathcal{C}_\mathrm{l}=\mathcal{C}_\mathrm{G}$. Hereafter, $\mathcal{C}$, $\mathcal{C}_\mathrm{l}$, $\mathcal{C}_\mathrm{G}$, and $\zeta_\mathrm{G}$ without a radial argument are evaluated at the characteristic scale $r_\mathrm{m}$.

At this scale, $\mathcal{C}_\mathrm{G}$ and $\zeta_\mathrm{G}$ are jointly Gaussian, with joint PDF
\begin{equation}
	P_\mathrm{G}(\mathcal{C}_\mathrm{G}, \zeta_\mathrm{G}) = \frac{1}{2\pi\,\sigma_\mathrm{c}\sigma_\mathrm{r} \sqrt{1-\gamma_\mathrm{cr}^2}}\, \exp\!\left[\,-\frac{\zeta_\mathrm{G}^2}{2\sigma_\mathrm{r}^2} -\frac{(\mathcal{C}_\mathrm{G}/\sigma_\mathrm{c} - \gamma_\mathrm{cr}\,\zeta_\mathrm{G}/\sigma_\mathrm{r})^2}{2(1-\gamma_\mathrm{cr}^2)} \right],
	\label{eq:PG_joint}
\end{equation}
where $\gamma_\mathrm{cr} \equiv \sigma_\mathrm{cr}^2/(\sigma_\mathrm{c} \sigma_\mathrm{r})$ is the correlation coefficient and the variances are~\cite{Young:2022phe,Ferrante:2022mui}
\begin{align}
	\sigma_\mathrm{c}^2    &= \frac{4f(w)^2}{9} \int_0^\infty \!\frac{\mathrm{d}k}{k}\, (k r_\mathrm{m})^4\, W^2(k r_\mathrm{m})\, T^2(k, r_\mathrm{m})\, \mathcal{P}_\zeta(k), \label{eq:sigma_c}\\
	\sigma_\mathrm{cr}^2 &= \frac{2f(w)}{3} \int_0^\infty \!\frac{\mathrm{d}k}{k}\, (k r_\mathrm{m})^2\, W(k r_\mathrm{m})\, W_s(k r_\mathrm{m})\, T^2(k, r_\mathrm{m})\, \mathcal{P}_\zeta(k), \label{eq:sigma_cr}\\
	\sigma_\mathrm{r}^2    &= \int_0^\infty \!\frac{\mathrm{d}k}{k}\, W_\mathrm{s}^2(k r_\mathrm{m})\, T^2(k, r_\mathrm{m})\, \mathcal{P}_\zeta(k). \label{eq:sigma_r}
\end{align}
Here $W(x) = 3(\sin x - x\cos x)/x^3$ is the top-hat window that volume-averages the density contrast, $W_\mathrm{s}(x) = \sin x/x$ is the spherical-shell window that angle-averages $\zeta_\mathrm{G}$, and $T(k, r_\mathrm{m})$ is the transfer function of Eq.~\eqref{eq:transfer} at horizon crossing $\eta=r_\mathrm{m}$.

The PBH mass follows the critical-collapse scaling~\cite{Choptuik:1992jv,Evans:1994pj,Niemeyer:1997mt,Musco:2008hv}
\begin{equation}
	M_{\mathrm{PBH}} = \mathcal{K} M_H (\mathcal{C} - \mathcal{C}_{\mathrm{th}})^{\gamma},
	\label{eq:Mpbh_critical}
\end{equation}
with the universal exponent $\gamma \simeq 0.36$ in the radiation-dominated era and the amplitude $\mathcal{K}\simeq4$~\cite{Musco:2008hv}, whose mild profile dependence enters $f_{\rm PBH}$ only linearly. Writing $x \equiv (M_{\mathrm{PBH}}/\mathcal{K} M_H)^{1/\gamma}$, so that $\mathcal{C}=\mathcal{C}_{\rm th}+x$, and inverting Eq.~\eqref{eq:Cl} on the physical type-I branch~\cite{Musco:2020jjb} gives
\begin{equation}
	\mathcal{C}_\mathrm{G} = \frac{2f(w)}{F'(\zeta_\mathrm{G})}\left[1-\sqrt{1-\frac{\mathcal{C}_{\mathrm{th}}+x}{f(w)}}\,\right].
	\label{eq:CG_threshold}
\end{equation}
The type-I ceiling $\mathcal{C}\le f(w)$ requires $x \le f(w)-\mathcal{C}_{\rm th}$, i.e., $M_H \ge M_H^{\min} = M_{\mathrm{PBH}}/[\mathcal{K}(f(w) - \mathcal{C}_{\mathrm{th}})^{\gamma}]$.

Combining these ingredients gives the differential PBH abundance~\cite{Ferrante:2022mui}
\begin{equation}
		f_{\mathrm{PBH}}(M_{\mathrm{PBH}}) = \frac{1}{\Omega_{\mathrm{DM}}} \int_{M_H^{\min}}^{\infty} \!\mathrm{d}\ln M_H \left(\frac{M_{\mathrm{eq}}}{M_H}\right)^{\!1/2} \Lambda \int_{-\infty}^{1/\beta} \!\mathrm{d}\zeta_\mathrm{G}\, \frac{P_\mathrm{G}(\mathcal{C}_\mathrm{G}, \zeta_\mathrm{G})}{F'(\zeta_\mathrm{G})},
	\label{eq:fPBH_mass}
\end{equation}
where
\begin{equation}
   \Lambda = \frac{\mathcal{K}}{\gamma}\, \frac{x^{1+\gamma}}{\sqrt{1-(\mathcal{C}_{\mathrm{th}}+x)/f(w)}} 
\end{equation}
combines $M_{\rm PBH}/M_H$ with the Jacobian ${\rm d}\mathcal{C}_\mathrm{l}/{\rm d}\ln M_{\rm PBH}$ of the critical-collapse relation, and $M_{\mathrm{eq}} \simeq 2.8\times 10^{17}\,M_\odot$ is the horizon mass at matter-radiation equality. For each $M_H$, the variances are evaluated at $r_\mathrm{m} = \kappa/k$ with $k$ given by Eq.~\eqref{eq:MH_k}, and the upper limit $\zeta_\mathrm{G}<1/\beta$ keeps the map of Eq.~\eqref{eq:atal} well defined.

Non-Gaussianity enters Eq.~\eqref{eq:fPBH_mass} via two distinct channels: (i) explicitly through the derivative $F'(\zeta_\mathrm{G})$, which appears in the Jacobian $1/F'(\zeta_\mathrm{G})$ and in the threshold relation \eqref{eq:CG_threshold}, and (ii) implicitly through the compaction parameters $\alpha$, $\mathcal{C}_{\rm th}$, and $\kappa$, which are evaluated on the non-Gaussian mean profile $\zeta(r) = F\left(\mu_{\rm th}\psi(r)\right)$. This treatment is physically justified because the threshold $\mathcal{C}_{\rm th}(\alpha)$ depends solely on the profile shape rather than the underlying statistics generating it~\cite{Escriva:2019phb,Musco:2020jjb}. For comparison, the Gaussian computation sets $F'(\zeta_\mathrm{G})=1$ and evaluates all compaction parameters on the Gaussian profile $\psi(r)$.

Our computation involves two residual approximations, namely characterizing the profile shape by the single parameter $\alpha$ and representing the entire peak ensemble by the mean profile $\psi(r)$, thereby neglecting peak-to-peak profile dispersions~\cite{Bardeen:1985tr}. The latter simplification is well justified, since such dispersions are naturally suppressed for high peaks, are further narrowed by the non-Gaussian mapping~\cite{Atal:2019cdz}, and affect the collapse threshold only at the percent level~\cite{Atal:2019erb}. Consequently, peak-to-peak scatter should broaden the differential PBH abundance only mildly, without significantly altering the integrated abundance.

\begin{figure}[!t]
    \centering
    \includegraphics[width=.55\textwidth]{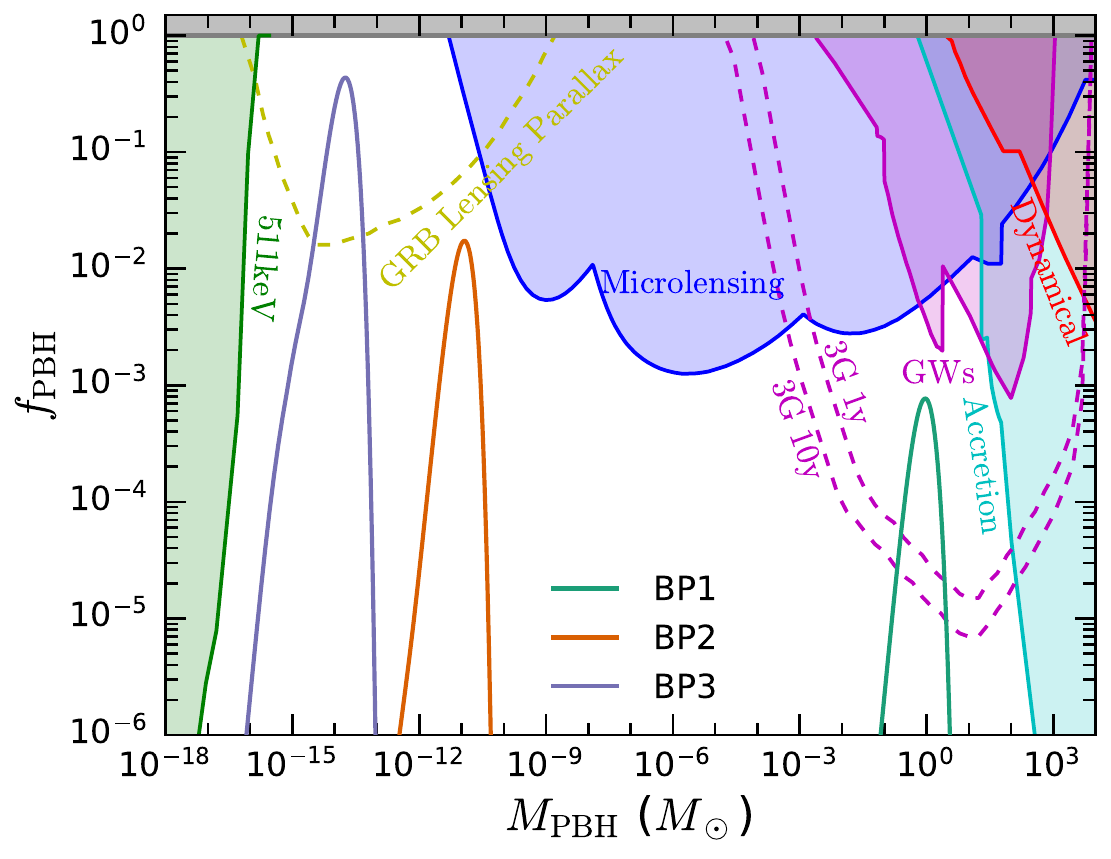}
    \caption{Present-day differential PBH abundances with non-Gaussian effects for BP1 (green line), BP2 (orange line), and BP3 (purple line). Colored shaded regions are excluded by various existing constraints arising from the 511~keV line (green)~\cite{DelaTorreLuque:2024qms}, microlensing (blue)~\cite{Niikura:2019kqi,Mroz:2024wia,Zumalacarregui:2017qqd,Macho:2000nvd,Croon:2020ouk,EROS-2:2006ryy,Oguri:2017ock,Blaineau:2022nhy,Esteban-Gutierrez:2023qcz,Leung:2022vcx}, gravitational waves (magenta)~\cite{LIGOScientific:2019kan,Kavanagh:2018ggo,Boybeyi:2024mhp,Chen:2019irf,Nitz:2022ltl}, accretion (light blue)~\cite{Manshanden:2018tze,Serpico:2020ehh,Hektor:2018qqw,Lu:2020bmd}, and dynamical effects (red)~\cite{Monroy-Rodriguez:2014ula,Brandt:2016aco}. The dashed lines show projected exclusion limits from future observations, including third-generation ground-based GW detectors with 1 and 10 years of observation (magenta)~\cite{Kalogera:2021bya} and the lensing parallax of $\gamma$-ray bursts (yellow)~\cite{Jung:2019fcs}.}
    \label{fig:fpbh}
\end{figure}

Evaluating Eq.~\eqref{eq:fPBH_mass} yields the present-day differential PBH abundances $f_\mathrm{PBH}(M_\mathrm{PBH})$ for the BPs with the non-Gaussian enhancement of the positive tail, as shown in \autoref{fig:fpbh}.
For BP1, BP2, and BP3, the $f_\mathrm{PBH}$ distributions peak around $10^{-0}$, $10^{-11}$, and $10^{-14}~M_\odot$, respectively.
We also compute the integrated PBH abundances $f_\mathrm{PBH}^\mathrm{tot,G}$ and $f_\mathrm{PBH}^\mathrm{tot,NG}$ for the Gaussian and Non-Gaussian cases, as summarized in \autoref{tab:derived}.
We find that the non-Gaussian enhancement is enormous, increasing the integrated abundance by $11$, $37$, and $48$ orders of magnitude for BP1, BP2, and BP3, respectively.

Constraints on the differential PBH abundance are derived from a variety of astrophysical and cosmological observations. These constraints arise from several processes, such as evaporation, gravitational lensing, dynamical interactions, accretion, and GW emissions. The leading evaporation limit comes from the 511~keV line~\cite{DelaTorreLuque:2024qms}. Lensing constraints originate from microlensing of stars in the M31 galaxy by Subaru~\cite{Croon:2020ouk}, in the Magellanic Clouds by MACHO~\cite{Macho:2000nvd} and EROS~\cite{EROS-2:2006ryy}, in the local neighborhood by Kepler~\cite{Griest:2013aaa}, and in the Galactic bulge by OGLE~\cite{Niikura:2019kqi,Mroz:2024wia}. Dynamical limits are given by disruption of wide binaries~\cite{Monroy-Rodriguez:2014ula} and the survival of the star clusters in Eridanus II and compact ultra-faint dwarf galaxies~\cite{Brandt:2016aco}. Accretion limits come from X-ray binaries~\cite{Manshanden:2018tze}, CMB anisotropies measured by Planck~\cite{Serpico:2020ehh}. GW bounds originate from LIGO observations of binary coalescences~\cite{LIGOScientific:2019kan,Kavanagh:2018ggo}. These constraints are displayed in \autoref{fig:fpbh}, with the help of the \texttt{PBHbounds} code~\cite{kavanagh2019bradkav}.
The differential PBH abundances predicted by BP1, BP2, and BP3 are consistent with all current bounds.
In addition, we show projected exclusion limits from future observations by third-generation ground-based GW detectors with 1 and 10 years of observation time~\cite{Kalogera:2021bya} and by the lensing parallax of $\gamma$-ray bursts~\cite{Jung:2019fcs}. 
These future experiments have the potential to probe BP1 and BP3.

\section{Scalar-induced gravitational waves}\label{sec:SIGWs}

In this section, we study the SIGW spectrum arising from the curvature perturbations amplified by the upward step.
We first evaluate the Gaussian contribution and then the non-Gaussian corrections.

\subsection{Gaussian contribution}\label{sec:sigw-gauss}

In the radiation-dominated era, large scalar perturbations originating from inflation can source second-order GWs, known as SIGWs. The perturbed metric in the conformal Newtonian gauge is~\cite{Malik:2008im}
\begin{equation}
	\mathrm{d} s^2=a^2(\eta)\left\{-(1+2 \Psi) \,\mathrm{d} \eta^2+\left[(1-2 \Psi) \delta_{i j}+\frac{h_{i j}}{2}\right] \mathrm{d} x^i \mathrm{d} x^j\right\},
\end{equation}
where the scale factor $a(\eta)$ is expressed as a function of the conformal time $\eta$. By neglecting vector perturbations and anisotropic stress, we set two scalar Bardeen potentials equal, $\Phi = \Psi$. Therefore, scalar and tensor perturbations are represented by $\Psi$ and $h_{ij}$, respectively.

We expand the tensor perturbations $h_{ij}$ in the Fourier space as
\begin{equation}
	h_{ij}(\bm{x},\eta)=\int\frac{\mathrm{d}^3k\,\mathrm{e}^{\mathrm{i}\bm{k}\cdot\bm{x}}}{(2\pi)^{3/2}}[h_{\bm{k}}^{+}(\eta)e_{ij}^{+}(\bm{k})+h_{\bm{k}}^{\times}(\eta)e_{ij}^{\times}(\bm{k})],
\end{equation}
where the polarization tensors for the plus- and cross-polarization states are defined as
\begin{align}
	e^{+}_{ij}(\bm{k}) &= \frac{1}{\sqrt{2}}
	\bigl[e_{i}(\bm{k})\,e_{j}(\bm{k})
	-\tilde e_{i}(\bm{k})\,\tilde e_{j}(\bm{k})\bigr], 
	\\
	e^{\times}_{ij}(\bm{k}) &= \frac{1}{\sqrt{2}}
	\bigl[e_{i}(\bm{k})\,\tilde e_{j}(\bm{k})
	+\tilde e_{i}(\bm{k})\,e_{j}(\bm{k})\bigr].
\end{align}
Here, $e_{i}(\bm{k})$ and $\tilde e_{i}(\bm{k})$ are two orthonormal basis vectors perpendicular to the wave vector $\bm{k}$.
The  polarization tensors satisfies the orthonormal relation $e^{\lambda}_{ij}(\bm k)\,e^{\lambda', ij}(\bm k)=\delta^{\lambda\lambda'}$ ($\lambda,\lambda' = +,\times$).

The equation of motion for the Fourier modes of the tensor perturbations $h^{\lambda}_{\bm{k}}$, sourced by scalar perturbations, is \cite{Ananda:2006af,Baumann:2007zm}
\begin{equation}
    h_{\bm{k}}^{\lambda\,\prime\prime}(\eta)+2\mathcal{H}h_{\bm{k}}^{\lambda\,\prime}(\eta)+k^2h^{\lambda\,}_{\bm{k}}(\eta)=4S^{\lambda\,}_{\bm{k}}(\eta),\quad
    \lambda = +,\times,
	\label{eq:tensor perturbation with source}
\end{equation}
where $\mathcal{H} = a^{\prime}/a$ is the conformal Hubble parameter. The source term $S^{\lambda}_{\bm{k}}$ arises from the quadratic interactions of the linear scalar perturbations, given by \cite{Ananda:2006af,Baumann:2007zm,Kohri:2018awv}
\begin{align}
	S^{\lambda}_{\bm{k}}(\eta)=&\int\frac{\mathrm{d}^3\tilde{k}}{(2\pi)^{3/2}}\,e^{\lambda}_{ij}(\bm{k})\tilde{k}^i\tilde{k}^j
	\nonumber\\
	&\times \left\{2\Psi_{\tilde{\bm{k}}}(\eta)\Psi_{\bm{k}-\tilde{\bm{k}}}(\eta)+\frac{1}{\mathcal{H}^2}\left[\Psi_{\tilde{\bm{k}}}^{\prime}(\eta)+\mathcal{H}\Psi_{\tilde{\bm{k}}}(\eta)\right]\left[\Psi_{\bm{k}-\tilde{\bm{k}}}^{\prime}(\eta)+\mathcal{H}\Psi_{\bm{k}-\tilde{\bm{k}}}(\eta)\right]\right\}.
	\label{eq:source}
\end{align}
During the radiation-dominated era, the Fourier modes of the Bardeen potential $\Psi_{\bm{k}}$ are related to the primordial curvature perturbations $\zeta(\bm{k})$ generated during inflation through the transfer function $T(k,\eta)$ of Eq.~\eqref{eq:transfer}:
\begin{equation}
	\Psi_{\bm{k}}(\eta) = \frac{2}{3} \, T(k,\eta)\, \zeta(\bm{k}).
	\label{eq:zeta to psi}
\end{equation}

The solution to Eq.~\eqref{eq:tensor perturbation with source} via the Green's function method is
\begin{equation}
	h^{\lambda}_{\bm{k}}(\eta)=\frac{4}{a(\eta)}\int_{\eta_{i}}^{\eta}\mathrm{d}\tilde{\eta}\, g_{\bm{k}}(\eta,\tilde{\eta})a(\tilde{\eta})S^{\lambda}_{\bm{k}}(\tilde{\eta}).
	\label{eq:h_k}
\end{equation}
Here, the Green's function $g_{\bm{k}}(\eta, \tilde{\eta})$ satisfies the equation of motion
\begin{equation}
	g_{\bm{k}}^{\prime\prime}(\eta,\tilde{\eta})+\left(k^2-\frac{a^{\prime\prime}}{a}\right)g_{\bm{k}}(\eta,\tilde{\eta})=\delta(\eta-\tilde{\eta}).
\end{equation}
During the radiation-dominated era, the scale factor evolves as $a(\eta) \propto \eta$, which implies $a^{\prime\prime}/a = 0$. In this case, the above equation simplifies and the Green's function reads
\begin{equation}
	g_{\bm{k}}(\eta,\tilde{\eta})=\frac{\sin\left[k(\eta-\tilde{\eta})\right]}{k}.
\end{equation}
The dimensionless power spectrum of tensor perturbations for each polarization, $\mathcal{P}^{\lambda}_h(k, \eta)$, is defined via the two-point correlation function
\begin{equation}
	\langle h^{\lambda}_{\bm{k}}(\eta)h^{\lambda'}_{\tilde{\bm{k}}}(\eta)\rangle
	\equiv\frac{2\pi^{2}}{k^{3}}\,\delta^{\lambda\lambda'}\delta^{(3)}(\bm{k}+\tilde{\bm{k}})\mathcal{P}^{\lambda}_{h}(k,\eta).
	\label{eq:p_h}
\end{equation}

The differential SIGW energy density corresponding to the tensor perturbations can be represented by the dimensionless quantity
\begin{equation}
	\Omega_{\mathrm{GW}}(k,\eta)\equiv\frac{1}{\rho_\mathrm{c}}\frac{\mathrm{d}\rho_{\mathrm{GW}}}{\mathrm{d}\ln k}=\frac{1}{48}\left(\frac{k}{aH}\right)^2\sum_{\lambda=+,\times}\overline{\mathcal{P}^{\lambda}_h(k,\eta)},
\end{equation}
where $\rho_\mathrm{c}$ is the critical energy density and the overline denotes the time average over the rapid oscillations of the modes deep inside the horizon.
Since the tensor perturbations are sourced by the scalar perturbations, $\Omega_\mathrm{GW}$ can be computed directly from the primordial curvature power spectrum $\mathcal{P}_\zeta$ for Gaussian perturbations. During the radiation-dominated era, $\Omega_{\mathrm{GW}}(k,\eta)$ for modes deep inside the horizon ($k\eta \gg 1$) approaches a time-independent value $\Omega_{\mathrm{GW}}^{\mathrm{G,RD}}(k)$, given by the integral~\cite{Kohri:2018awv,Espinosa:2018eve}
\begin{equation}
	\Omega_{\mathrm{GW}}^{\mathrm{G,RD}}(k)=\int_{0}^{\infty}\mathrm{d}v\int_{|1-v|}^{1+v}\mathrm{d}u\,\mathcal{T}(u,v)\mathcal{P}_{\zeta}(ku)\mathcal{P}_{\zeta}(kv),
	\label{eq:Omega}
\end{equation}
where the integration variables are $u=|\bm{k} - \tilde{\bm{k}}|/k$ and $v=\tilde{k}/k$. The integration kernel $\mathcal{T}(u,v)$ is
\begin{align}
	\mathcal{T}(u,v) &= \frac{1}{12}\left[\frac{4v^2-(1-u^2+v^2)^2}{4uv}\right]^{2}
	\left[\frac{3(u^{2}+v^{2}-3)}{4u^{3}v^{3}}\right]^{2} \nonumber \\
	&\quad \times \bigg\{ \left[-4uv+(u^{2}+v^{2}-3)\ln\left|\frac{3-(u+v)^{2}}{3-(u-v)^{2}}\right|\right]^{2} + \pi^{2}(u^{2}+v^{2}-3)^{2}\Theta(u+v-\sqrt{3}) \bigg\},
	\label{eq:kernel}
\end{align}
where $\Theta$ denotes the Heaviside step function.

\subsection{Non-Gaussian corrections}\label{sec:sigw-ng}

Equation~\eqref{eq:Omega} holds strictly for Gaussian perturbations, for which the scalar four-point function sourcing the tensor modes factorizes into products of the bare power spectrum $\mathcal{P}_\zeta$. For non-Gaussian perturbations $\zeta = F(\zeta_\mathrm{G})$ generated by a local nonlinear mapping of a Gaussian field $\zeta_\mathrm{G}$ with power spectrum $\mathcal{P}_\zeta$, the four-point function receives both a disconnected correction (through the full non-Gaussian power spectrum $\mathcal{P}_\zeta^{\rm NG}$) and a connected trispectrum contribution. To treat both nonperturbatively, we introduce the Gaussian two-point correlation function and variance,
\begin{equation}
	\xi_\mathrm{G}(r)\equiv\langle\zeta_\mathrm{G}(\bm{x})\,\zeta_\mathrm{G}(\bm{x}+\bm{r})\rangle=\int\!\mathrm{d}\ln q\,\mathcal{P}_\zeta(q)\,\mathrm{sinc}(qr),
	\qquad
	\sigma^2\equiv\xi_\mathrm{G}(0),
	\label{eq:xiG}
\end{equation}
and expand $F(\zeta_\mathrm{G})$ in probabilists' Hermite polynomials $\mathrm{He}_n(x)$~\cite{Veermae:2026yzz,Allegrini:2026jqt,Iovino:2025cdy},
\begin{equation}
	F(\zeta_\mathrm{G}) = \sum_{n=1}^{\infty} C_n\,\sigma^n\,\mathrm{He}_n\!\left(\frac{\zeta_\mathrm{G}}{\sigma}\right),
	\qquad
	C_n = \frac{\big\langle F(\zeta_\mathrm{G})\,\mathrm{He}_n(\zeta_\mathrm{G}/\sigma)\big\rangle}{n!\,\sigma^n},
	\label{eq:hermite}
\end{equation}
where the expectation value is taken over the Gaussian distribution of $\zeta_\mathrm{G}$. We shift $F \to F - \langle F \rangle$ so that $\langle\zeta\rangle=0$ ($C_0=0$), which merely redefines the homogeneous background~\cite{Veermae:2026yzz}.

Because the polynomials $\mathrm{He}_n(x)$ are orthogonal with respect to the Gaussian weight, all self-contractions at a single spacetime point are automatically absorbed into the coefficients $C_n$. Consequently, any $N$-point correlation function of $\zeta$ is expanded by the Kibble-Slepian formula~\cite{kibble1945extension,slepian1972symmetrized} as a sum over multigraphs with vertices $C_n$ connected by lines $\xi_{ij}\equiv\xi_\mathrm{G}(|\bm{x}_i-\bm{x}_j|)$~\cite{Veermae:2026yzz}. For $N=2$, this reduces to Mehler's formula, $\langle\zeta(\bm{x}_1)\zeta(\bm{x}_2)\rangle = \sum_{n=1}^{\infty} n!\,C_n^2\,\xi_{12}^n$, giving the resummed non-Gaussian power spectrum
\begin{equation}
	\mathcal{P}_\zeta^{\rm NG}(k) = \sum_{n=1}^\infty n!\,C_n^2\,\mathcal{P}_\zeta^{*n}(k),\qquad
	\mathcal{P}_\zeta^{*n}(k) \equiv \frac{k^3}{2\pi^2}\int\!\mathrm{d}^3r\, e^{-\mathrm{i}\bm{k}\cdot\bm{r}}\,\xi_\mathrm{G}^n(r),
	\label{eq:Png}
\end{equation}
where $\mathcal{P}_\zeta^{*1}=\mathcal{P}_\zeta$ is the bare spectrum, $\mathcal{P}_\zeta^{*n}$ ($n\ge 2$) denotes its $n$-fold convolution power, and $\int\!\mathrm{d}\ln k\,\mathcal{P}_\zeta^{*n}(k) = \sigma^{2n}$.

Note that even the $n=1$ term in Eq.~\eqref{eq:Png} is dressed by $C_1^2$ (for the logarithmic mapping, $C_1^2 = 1 + 2\beta^2\sigma^2 + \cdots$), which directly reproduces the resummation of self-closed tadpole loops into effective vertices in the standard perturbative expansion in $f_{\rm NL}, g_{\rm NL}, \cdots$~\cite{Byrnes:2007tm,Abe:2022xur,Yuan:2023ofl,Perna:2024ehx,Li:2025met}. Unlike a truncated Taylor expansion, however, the Hermite projections $C_n$ are nonperturbative and remain well defined even when $F(\zeta_\mathrm{G})$ has a finite radius of convergence~\cite{Veermae:2026yzz}.

The disconnected correction to the SIGW spectrum is then given by
\begin{equation}
	\Delta\Omega_{\mathrm{GW}}^{\mathrm{disc,RD}}(k) = \int_{0}^{\infty}\!\mathrm{d}v\int_{|1-v|}^{1+v}\!\mathrm{d}u\;
	\mathcal{T}(u,v)\left[\mathcal{P}_\zeta^{\rm NG}(ku)\,\mathcal{P}_\zeta^{\rm NG}(kv) - \mathcal{P}_\zeta(ku)\,\mathcal{P}_\zeta(kv)\right],
	\label{eq:Omdisc}
\end{equation}
which accounts for all disconnected contractions with fully dressed propagators.
In practice, we retain terms up to $n\le 3$ in Eq.~\eqref{eq:Png}. Since higher orders are suppressed by $(\beta\sigma)^2$, this truncation affects the non-Gaussian correction well below the percent level.

In addition, the connected trispectrum of $\zeta$, defined by~\cite{Okamoto:2002ik,Kogo:2006kh,Byrnes:2006vq}
\begin{equation}
	\langle\zeta_{\bm{k}_1}\zeta_{\bm{k}_2}\zeta_{\bm{k}_3}\zeta_{\bm{k}_4}\rangle_{\rm conn} = (2\pi)^3\,\delta^{(3)}\!\left(\bm{k}_1+\bm{k}_2+\bm{k}_3+\bm{k}_4\right) T_\zeta(\bm{k}_1,\bm{k}_2,\bm{k}_3,\bm{k}_4)
	\label{eq:Tzeta_def}
\end{equation}
contributes to $\Omega_{\rm GW}$ starting at two loops through the tree-level trispectrum. To write this term explicitly, we factorize the kernel~\eqref{eq:kernel} as
\begin{equation}
    \mathcal{T}(u,v) = \frac{1}{12} Q^2(u,v) \left\{ [I^\mathrm{c}(u,v)]^2 + [I^\mathrm{s}(u,v)]^2 \right\},
\end{equation}
where
\begin{align}
	Q(u,v) &= \frac{4v^2-(1-u^2+v^2)^2}{4uv},\nonumber\\
	I^\mathrm{c}(u,v) &= \frac{3\pi\,(u^2+v^2-3)^2}{4u^3v^3}\,\Theta(u+v-\sqrt{3}),\nonumber\\
	I^\mathrm{s}(u,v) &= \frac{3\,(u^2+v^2-3)}{4u^3v^3} \left[(u^2+v^2-3)\ln\left|\frac{3-(u+v)^2}{3-(u-v)^2}\right|-4uv\right],
	\label{eq:QIcs}
\end{align}
are the transverse-traceless projection prefactor and the cosine and sine amplitudes of the late-time tensor transfer function, respectively~\cite{Kohri:2018awv}. The connected correction then reads
\begin{equation}
	\Delta\Omega_{\mathrm{GW}}^{\mathrm{conn,RD}}(k) = \frac{k^3}{24\pi^2} \int\!\frac{\mathrm{d}^3q_1\,\mathrm{d}^3q_2}{(2\pi)^6}\, u_1v_1u_2v_2\,Q_1Q_2\,\big(I^\mathrm{c}_1I^\mathrm{c}_2+I^\mathrm{s}_1I^\mathrm{s}_2\big)\cos2\varphi\; T_\zeta(\bm{q}_1,\bm{k}-\bm{q}_1,-\bm{q}_2,\bm{q}_2-\bm{k}),
	\label{eq:Omconn}
\end{equation}
where $Q_i \equiv Q(u_i,v_i)$ and $I^\mathrm{c,s}_i \equiv I^\mathrm{c,s}(u_i,v_i)$, with $u_i \equiv |\bm{k}-\bm{q}_i|/k$ and $v_i \equiv q_i/k$ satisfying $u_i v_i Q_i = q_{i\perp}^2/k^2$, and $\varphi$ is the azimuthal angle between the transverse components $\bm{q}_{1\perp}$ and $\bm{q}_{2\perp}$.

At tree level in the dressed vertices $C_n$, the local trispectrum entering Eq.~\eqref{eq:Omconn} takes the form~\cite{Sasaki:2006kq,Byrnes:2006vq,Wands:2010af}
\begin{align}
	T_\zeta^{\rm tree} ={}& 4C_1^2C_2^2\big[P_\zeta(|\bm{k}_1+\bm{k}_3|)\,P_\zeta(k_3)\,P_\zeta(k_4) + 11\ \text{perms}\big] \nonumber\\
	&{}+ 6C_1^3C_3\big[P_\zeta(k_2)\,P_\zeta(k_3)\,P_\zeta(k_4) + 3\ \text{perms}\big].
	\label{eq:Ttree}
\end{align}
Expressed in terms of the dressed spectrum $C_1^2P_\zeta$, Eq.~\eqref{eq:Ttree} matches the standard local parametrization with $\tau_{\rm NL} = 4C_2^2/C_1^4 \simeq \beta^2$ and $g_{\rm NL} = 25C_3/(9C_1^3) \simeq 25\beta^2/27$. The $\cos2\varphi$ projector in Eq.~\eqref{eq:Omconn} eliminates all $\varphi$-independent terms (the $s$-channel pairings and the star topology), leaving only the $t$- and $u$-channel exchanges~\cite{Unal:2018yaa,Adshead:2021hnm,Garcia-Saenz:2022tzu}. Residual soft infrared divergences in the collapsed limits of these exchanged momenta~\cite{Garcia-Saenz:2022tzu} are regulated by an infrared cutoff, to which the integrated spectrum is insensitive.

We evaluate Eq.~\eqref{eq:Omconn} using the tree-level trispectrum~\eqref{eq:Ttree}, neglecting loop diagrams in $T_\zeta$ such as the one-loop planar and nonplanar contributions (three-loop in $\Omega_{\rm GW}$)~\cite{Garcia-Bellido:2017aan,Unal:2018yaa,Adshead:2021hnm}. To quantify this approximation, we note that in position space the exact connected four-point function of $\zeta = F(\zeta_\mathrm{G})$ reduces to a four-dimensional Gaussian expectation value fixed by $\xi_{ij}$~\cite{Veermae:2026yzz}. Evaluating it by Gauss-Hermite quadrature at representative configurations with separations $\sim 1/k_{\rm peak}$, we find that the neglected loop corrections amount to only $3$--$5.5\%$ of the tree-level contribution, shifting $\Delta\Omega_{\rm GW}/\Omega_{\rm GW}$ by at most $0.013\%$.

Collecting the Gaussian, disconnected, and connected contributions in the radiation-dominated era leads to $\Omega_{\mathrm{GW}}^{\mathrm{tot,RD}}(k) = \Omega_{\mathrm{GW}}^{\mathrm{G,RD}}(k) + \Delta\Omega_{\mathrm{GW}}^{\mathrm{disc,RD}}(k) + \Delta\Omega_{\mathrm{GW}}^{\mathrm{conn,RD}}(k)$. We relate each component $\Omega_{\mathrm{GW}}^{i,\mathrm{RD}}(k)$ to its present-day spectrum $\Omega^i_{\mathrm{GW}}(k)$ through
\begin{equation}
	\Omega^i_{\mathrm{GW}}(k)h^2 = c_{g}\,\Omega_{\mathrm{r},0}h^2\,\Omega_{\mathrm{GW}}^{i,\mathrm{RD}}(k),
	\label{eq:Omega_now}
\end{equation}
since the GW energy density evolves like radiation after generation. Here $\Omega_{\mathrm{r},0}h^2 \simeq 4.2\times10^{-5}$ is the present-day radiation density parameter~\cite{Planck:2018vyg}, and
\begin{equation}
	c_g = \frac{g_*}{g_*^0}\left(\frac{g_{*,s}^0}{g_{*,s}}\right)^{4/3}
\end{equation}
accounts for the change in the effective relativistic degrees of freedom associated with energy and entropy, $g_*$ and $g_{*,s}$~\cite{Borsanyi:2016ksw}. Using the full Standard Model content at very early times, $g_* = g_{*,s} = 106.75$, together with the present-day values $g_*^0=3.36$ and $g_{*,s}^0=3.91$, we have $c_g \simeq 0.39$.
Applying Eq.~\eqref{eq:Omega_now} to each component yields the present-day total spectrum $\Omega_{\mathrm{GW}}^\mathrm{tot}(k) = \Omega_{\mathrm{GW}}^{\mathrm{G}}(k) + \Delta\Omega_{\mathrm{GW}}^{\mathrm{disc}}(k) + \Delta\Omega_{\mathrm{GW}}^{\mathrm{conn}}(k)$.

\begin{figure}[!t]
    \centering
    \includegraphics[width=.5\textwidth]{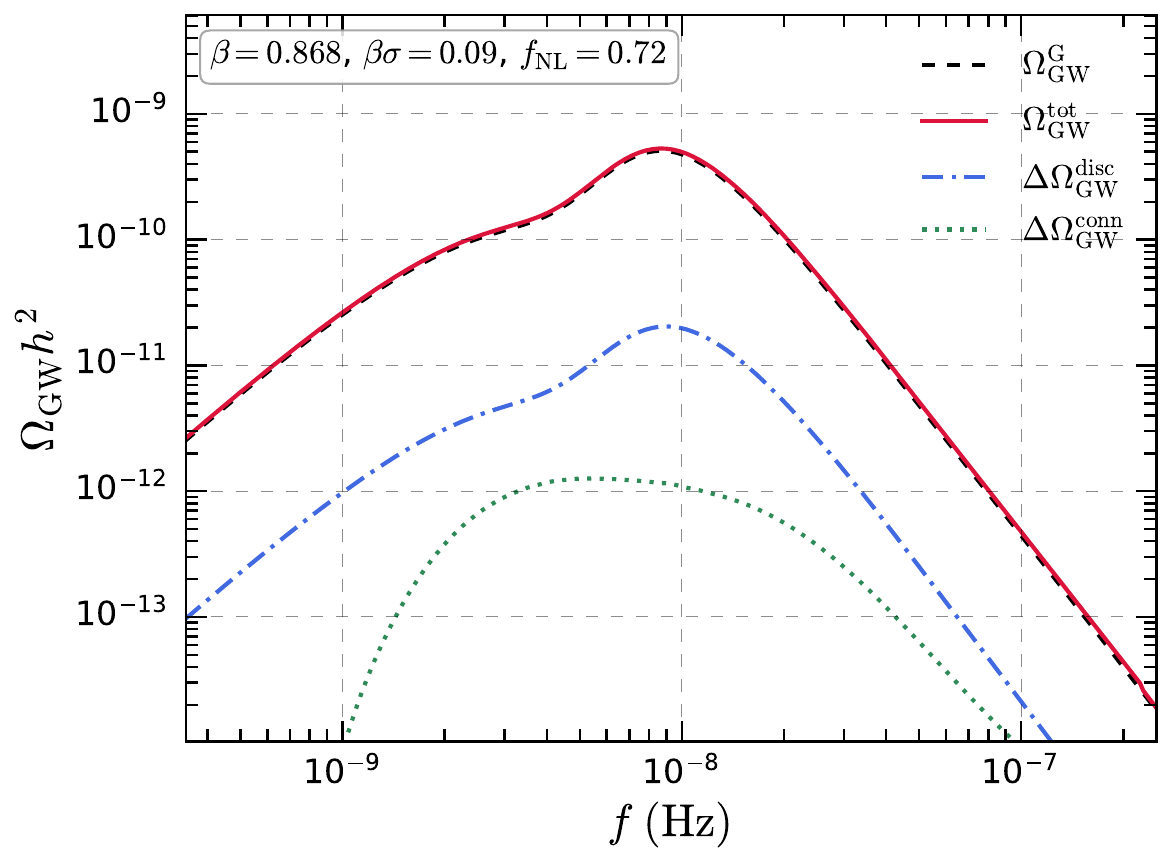}
    \caption{SIGW spectra for BP1: the Gaussian prediction $\Omega_{\rm GW}^{\rm G}h^2$ (black dashed), the total prediction $\Omega_{\rm GW}^{\rm tot}h^2=\Omega_{\rm GW}^{\rm G}h^2+\Delta\Omega_{\rm GW}^{\rm disc}h^2+\Delta\Omega_{\rm GW}^{\rm conn}h^2$ (red solid), and the contributions from the disconnected (blue dash-dotted) and connected corrections (green dotted).}
    \label{fig:sigwng}
\end{figure}

At the spectral peak, the relative sizes of the two corrections can be understood analytically. From $\int\!\mathrm{d}\ln k\,\mathcal{P}_\zeta^{*n}(k) = \sigma^{2n}$, the $n=1$ and $n=2$ terms of Eq.~\eqref{eq:Png} carry relative weights $C_1^2-1 \simeq 2\beta^2\sigma^2$ and $2C_2^2\sigma^2 \simeq \beta^2\sigma^2/2$. Because $\Omega_{\mathrm{GW}}\propto\mathcal{P}_\zeta^2$, both weights double in the SIGW spectrum, yielding $\Delta\Omega_{\mathrm{GW,peak}}^{\mathrm{disc}}/\Omega^\mathrm{G}_{\mathrm{GW,peak}} \simeq 5\beta^2\sigma^2$ with an approximate $4+1$ split: the $n=1$ tadpole contributes $C_1^4-1 \simeq 4\beta^2\sigma^2$, while the two-propagator $n=2$ channel (corresponding to the hybrid diagram in Refs.~\cite{Unal:2018yaa,Adshead:2021hnm}) adds $\beta^2\sigma^2$. By contrast, the connected contribution is of order $\tau_{\rm NL}\sigma^2 \simeq \beta^2\sigma^2$ before angular projection and is further suppressed by the $\cos2\varphi$ filter, remaining well below the disconnected correction and consistent with the results of Ref.~\cite{Garcia-Saenz:2022tzu}. \autoref{tab:sigwng} compiles the numerical peak values for the BPs, which closely reproduce this scaling, while \autoref{fig:sigwng} displays the full frequency dependence for BP1.
Nevertheless, the non-Gaussian corrections raise the GW spectra by only a few percent.

\begin{table}[t]
	\centering
    \caption{Peak values of the Gaussian and non-Gaussian SIGW spectra for the BPs, showing the non-Gaussianity strength $\beta\sigma$, the peak amplitudes $\Omega_{\rm GW,peak}^{\rm G}h^2$ and $\Omega_{\rm GW,peak}^{\rm tot}h^2$, and the non-Gaussian corrections $\Delta\Omega^{\mathrm{disc/conn}}_{\rm GW,peak}/\Omega^\mathrm{G}_{\rm GW,peak}$ for disconnected and connected contributions.}
	\label{tab:sigwng}
	\setlength{\tabcolsep}{1em}
	\begin{tabular}{cccccc}
		\toprule
		 & $\beta\sigma$ & $\Omega_{\rm GW,peak}^{\rm G}h^2$ & $\Omega_{\rm GW,peak}^{\rm tot}h^2$
		& disc. & conn. \\
		\midrule
		BP1 & $0.090$ & $5.094\times10^{-10}$ & $5.310\times10^{-10}$
		& $+4.00\%$ & $+0.23\%$ \\
		BP2 & $0.102$ & $1.037\times10^{-10}$ & $1.093\times10^{-10}$
		& $+5.15\%$ & $+0.23\%$ \\
		BP3 & $0.107$ & $7.298\times10^{-11}$ & $7.734\times10^{-11}$
		& $+5.72\%$ & $+0.24\%$ \\
		\bottomrule
	\end{tabular}
\end{table}

\begin{figure}[!t]
	\centering	\includegraphics[width=.6\textwidth]{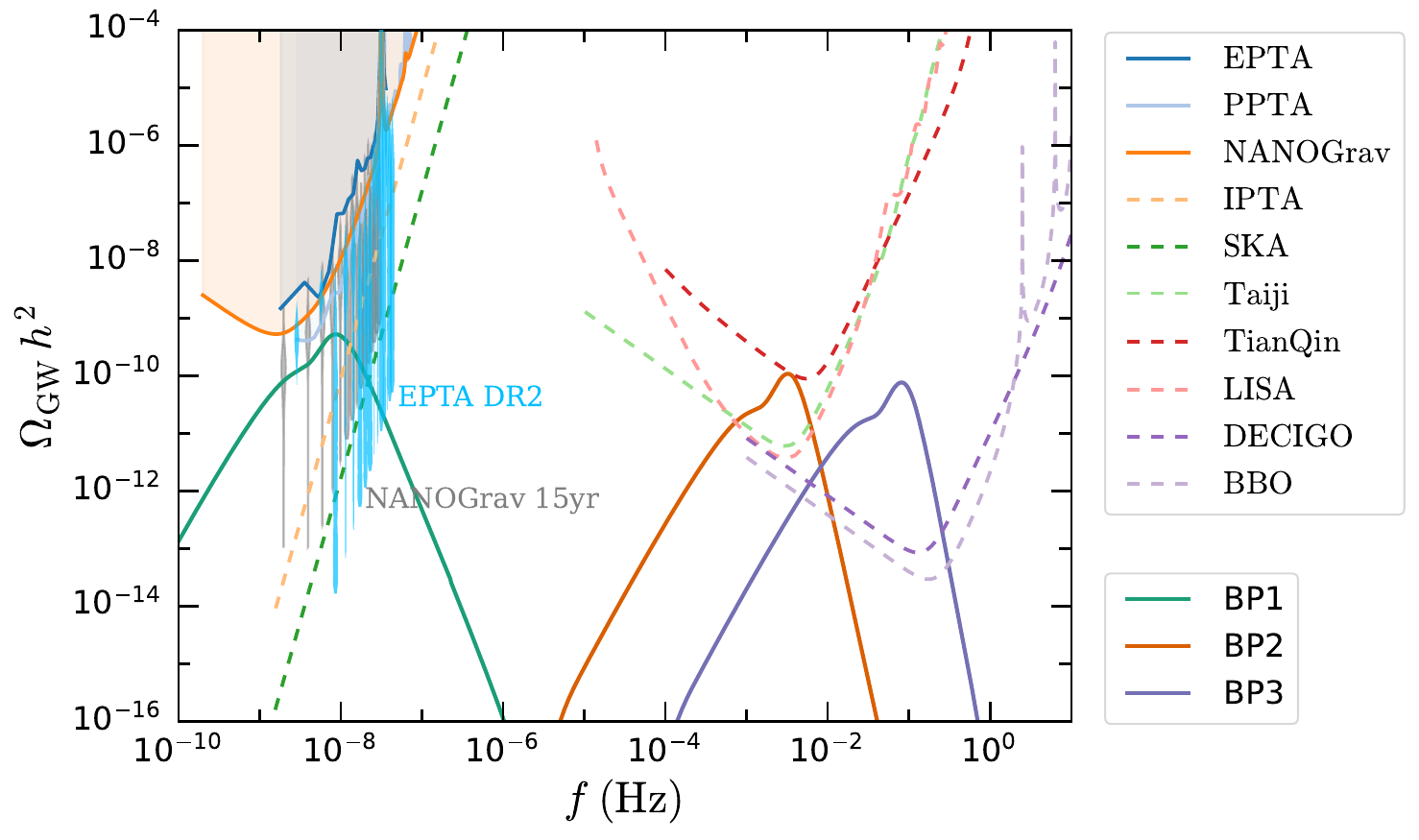}
	\caption{Predicted total SIGW spectra $\Omega_{\mathrm{GW}} h^2$ for BP1 (green line), BP2 (orange line), and BP3 (purple line).
    For comparison, exclusion limits from current GW experiments (solid lines) and sensitivity curves of future GW observatories (dashed lines) are also shown, including EPTA \cite{EPTA:2015qep}, PPTA \cite{Shannon:2015ect}, NANOGrav \cite{NANOGrav:2023ctt}, IPTA \cite{Schmitz:2020syl}, SKA \cite{Schmitz:2020syl}, LISA \cite{LISA:2017pwj}, Taiji \cite{Ruan:2018tsw}, TianQin \cite{TianQin:2015yph}, DECIGO \cite{Kawamura:2011zz}, and BBO \cite{Crowder:2005nr}. Gray and cyan violins represent the posterior distributions corresponding to evidence of an SGWB observed in the NANOGrav 15-yr \cite{NANOGrav:2023hvm} and EPTA DR2 \cite{EPTA:2023xxk,EPTA:2023fyk} datasets.}
	\label{fig:OmegaGW}
\end{figure}

By adjusting the step parameters, the peak of the SIGW spectrum $\Omega_{\rm GW}^\mathrm{tot} h^2$ can be placed in any of the PTA, LISA or DECIGO/BBO bands. The chosen BPs realize each case, and \autoref{fig:OmegaGW} shows the resulting total SIGW spectra.
For comparison, in \autoref{fig:OmegaGW} we also show the existing exclusion limits from the PTA experiments EPTA~\cite{EPTA:2015qep}, PPTA~\cite{Shannon:2015ect}, and NANOGrav~\cite{NANOGrav:2023ctt}, as well as the sensitivity curves of the future PTA experiments IPTA~\cite{Schmitz:2020syl} and SKA~\cite{Schmitz:2020syl}, which cover the $10^{-9}\text{--}10^{-6}~\mathrm{Hz}$ frequency band. In the $10^{-5}\text{--}10~\mathrm{Hz}$ band, the sensitivity curves of the future space-borne laser interferometers LISA~\cite{LISA:2017pwj}, TianQin~\cite{TianQin:2015yph}, Taiji~\cite{Ruan:2018tsw}, DECIGO~\cite{Kawamura:2011zz}, and BBO~\cite{Crowder:2005nr} are plotted.
In addition, the gray and cyan violins in \autoref{fig:OmegaGW} denote the posterior distributions of a potential SGWB signal reconstructed from the NANOGrav 15-yr~\cite{NANOGrav:2023hvm} and EPTA DR2~\cite{EPTA:2023xxk,EPTA:2023fyk} datasets.
The SIGW spectrum of BP1 is consistent with these posteriors and can be further tested with the future IPTA and SKA experiments
The SIGW spectra of BP2 and BP3, by constrast, lie well within the reach of future space-borne laser interferometers.

\section{Conclusions}\label{sec:conclusions}

In this work, we have computed the non-Gaussian statistics generated when a single-field KKLT inflaton crosses a small sigmoidal upward step in the potential and we have propagated them to two observables that probe very different parts of the distribution, the PBH abundance and the SIGW spectrum.
The step drives a short USR phase, from which the system relaxes to an attractor through a graceful exit.
Extracting the map $\zeta=F(\zeta_\mathrm{G})$ numerically with the $\delta N$ formalism, we find that it is reproduced perfectly, over the whole sampled range, by the one-parameter logarithmic form $F(\zeta_\mathrm{G})=-\beta^{-1}\ln(1-\beta\zeta_\mathrm{G})$.
The fit fixes $\beta=6f_{\rm NL}/5=0.868$, $1.624$, and $1.905$ for BP1, BP2, and BP3.
Because $\beta>0$, the map is strictly increasing and convex on its domain, so it leaves the bulk of the distribution near-Gaussian while turning the large-$\zeta$ tail into the exponential form $P(\zeta)\propto\mathrm{e}^{-\beta\zeta}$.

For the PBH abundance, we have adopted the compaction-function formalism, in which the same non-Gaussianity enters through two channels: explicitly through the Jacobian $1/F'$ and the threshold relation, and implicitly through the shape parameters $\alpha$, $\mathcal{C}_{\rm th}$ and $\kappa$, which we evaluate self-consistently on the non-Gaussian mean profile $F(\mu_{\rm th}\psi(r))$.
The non-Gaussian profile differs systematically from the Gaussian one, and all the shifts act in the same direction, lowering the effective barrier for collapse.
Compared with the Gaussian case, non-Gaussianity raised the integrated PBH abundance by $11$, $37$, and $48$ orders of magnitude for BP1, BP2, and BP3, respectively.
The resulting differential PBH abundances peak at $10^{0}$, $10^{-11}$, and $10^{-14}\,M_\odot$ for BP1, BP2, and BP3, and are consistent with all current observational bounds.
In addition, future third-generation ground-based GW detectors can test the differential abundance of BP1, while future observations of $\gamma$-ray burst lensing parallax could probe BP3.

For the SIGW spectrum, we have expanded the map $F(\zeta_\mathrm{G})$ in probabilists' Hermite polynomials, which resums every disconnected contraction through Mehler's formula and dresses the propagators.
Moreover, we have added the connected trispectrum at tree level in the dressed vertices.
With the three BPs targeting the PTA, LISA, and DECIGO/BBO bands, non-Gaussianity raises the peaks of the SIGW spectra by only $4.23$--$5.96\%$.
The total SIGW spectra of BP1, BP2, and BP3 are within reach of future PTA experiments and space-borne laser interferometers.

The sharp contrast between the two observables has a single origin, since both are controlled by $\beta\sigma$, but probe different parts of the distribution. $\Omega_{\rm GW}\propto\mathcal{P}_\zeta^2$ is set by the bulk of the distribution, where the map changes the variance only at $\mathcal{O}(\beta^2\sigma^2)$, whereas $f_{\rm PBH}$ samples the exponential tail, whose slope $\beta$ no perturbative truncation can capture.
This also delimits the validity of both results.
The percent-level SIGW corrections hold in the weak-non-Gaussianity regime $\beta\sigma\ll 1$ realized by the benchmarks, while the PBH abundance is computed nonperturbatively in the map and remains reliable for moderate $\beta\sigma$.
The same machinery can be applied to other single-field features that generate local non-Gaussianity.

\begin{acknowledgments}

This work is supported by the National Natural Science Foundation of China under Grant No. 12575115.

\end{acknowledgments}

\bibliographystyle{utphys}
\bibliography{refs}

\end{document}